\documentclass[a4paper,12pt]{article}
\pdfoutput=1
\usepackage{epsfig}
\usepackage{mathrsfs}
\usepackage{amssymb}
\usepackage{amsfonts}
\usepackage{amsmath}
\usepackage{euscript}
\usepackage{verbatim}
\usepackage{latexsym}
\usepackage{graphicx}
\usepackage{caption}
\usepackage{float}
\usepackage{subcaption}
\usepackage{tikz} 
\usepackage{amsthm}
\usepackage{xcolor}
\usepackage[normalem]{ulem}
\usepackage{cancel}

\usepackage{titlesec}

\titleformat{\section}
  {\normalfont\large\bfseries}{\thesection}{1em}{}
\titleformat{\subsection}
  {\normalfont\normalsize\bfseries}{\thesubsection}{1em}{}
\titleformat{\subsubsection}
  {\normalfont\normalsize\bfseries}{\thesubsubsection}{1em}{}

\usepackage{hyperref}
\hypersetup{
    colorlinks=true,
    linkcolor=black,
    citecolor=black,
    urlcolor=blue
}

\usepackage{booktabs}
\usepackage{appendix}

\def\baselinestretch{1.2}
\catcode`\@=11
\@addtoreset{equation}{section}

\catcode`@=12

\newcommand{\beq}{\begin{equation}}
\newcommand{\eeq}{\end{equation}}
\newcommand{\bea}{\begin{eqnarray}}
\newcommand{\eea}{\end{eqnarray}}

\def\Tr{\hbox{\rm Tr}}
\def\Im{\hbox{\rm Im}}
\def\Re{\hbox{\rm Re}}
\def\IZ{{\mathbb Z}}
\def\IR{{\mathbb R}}
\def\IC{{\mathbb C}}

\newcommand{\Sbb}{\ensuremath{\mathbb S}}
\newcommand{\dS}{\mathrm{dS}}
\newcommand{\obs}{\mathrm{obs}}
\newcommand{\hor}{\mathrm{hor}}

\theoremstyle{definition}
\newtheorem{definition}{Definition}[section]

\newtheorem{lemma}[definition]{Lemma}

\newtheorem{remark}[definition]{Remark}

\begin{document}

\hypersetup{pageanchor=false}
\begin{titlepage}
\def\thefootnote{\fnsymbol{footnote}}

\begin{center}
{\large
{\bf de Sitter Quantum Gravity from Observer Bootstrap}}
\end{center}

\begin{center}
\hspace{0.2cm}
Chethan Krishnan$^a$\footnote{\texttt{chethan.krishnan.physics@gmail.com}}
\end{center}

\renewcommand{\thefootnote}{\arabic{footnote}}

\begin{center}
$^a$ {Center for High Energy Physics,\\
Indian Institute of Science, Bangalore 560012, India}\\
\end{center}
\vspace{-0.15in}
\noindent

\begin{center} {\bf Abstract} \end{center}
We propose a nonperturbative approach to $2+1$-dimensional de Sitter quantum gravity that takes the (analytically continued) Virasoro gluing skeleton as the fundamental object, rather than individual CFTs. This provides a framework for holographic theories naturally formulated in terms of closed Wilson networks representing observers and their interactions, rather than boundary duals. The observer spectrum, couplings and a microscopic torus vacuum closing are to be bootstrapped by imposing gluing consistency, including associativity of observer interactions and compatibility of spherical and torus gluings. A discrete CRT involution relates the two chiral sectors, and together with a bilinear gluing reversal, defines the network adjoint used to impose positivity across $S^2$ cuts in $S^3$. Any solution satisfying the gluing and positivity conditions admits a quantum interpretation in terms of physical preparations and relational probabilities, without a preferred global time. For a macroscopic observer unknot in $S^3$, an {\em effective} vacuum-closing prescription yields a semiclassical sphere amplitude, linking entanglement across the horizon to a count of microscopic states compatible with a fixed macroscopic geometry. For empty de Sitter space, its logarithm leads to the Gibbons-Hawking entropy as well as the $-3\log S_{\rm dS}$ correction.  The same prescription also reproduces the results for conical defects. The sphere amplitude is manifestly non-negative and does not suffer from the phase ambiguity associated to the conformal mode in Euclidean gravity. Our approach suggests that the (macroscopic) Hartle-Hawking wave function describes an ensemble of microscopic states. The analytically continued gluing idea has natural generalizations to higher dimensional de Sitter, with conformal BF theory playing the role of the bootstrap skeleton, as suggested in arXiv:2610.03652.

\vspace{1.6 cm}
\vfill

\end{titlepage}

{\renewcommand{\baselinestretch}{1.0}\normalsize
\setlength{\parskip}{0pt}\tableofcontents}

\setcounter{footnote}{0}

\section{Gluing Calculus as the Primitive Bulk Structure}
\label{sec:intro}

String theory often feels like an analytic continuation of the real world, to a realm where supersymmetry is more abundant, AdS is the natural vacuum, and (accelerating) cosmologies are either impossible or difficult. In spite of this, it is evident that string theory contains both insights about quantum gravity, as well as ingredients for particle physics. Perhaps the deepest lessons about quantum gravity that we have learned in string theory are in the context of large-$N$ gauge theories, black holes, and the AdS/CFT correspondence. Even though its origins are stringy and supersymmetric, AdS/CFT \cite{MaldacenaAdS, WittenAdS} may offer us a possible path to the real world, because non-supersymmetric CFTs do exist. More generally, it contains lessons (not the least of which is holography) that one can hope are transferable to more realistic universes. 

The particular lesson that we will take seriously in this paper, is the observation that CFTs have a non-perturbative definition via sewing consistency as the bootstrap principle. The philosophy we will explore is that it is this bootstrap infrastructure that should be analytically continued ``back to the real world", and not individual CFTs themselves. This infrastructure consists of conformal blocks, their gluing pairings, and fusion, braiding, modular and twist operations, together with their consistency relations and analytic-continuation prescriptions. This is the object that we will call the gluing calculus, gluing skeleton, TQFT skeleton, or sometimes simply the TQFT (even though it need not be defined on the full space of bordisms). We will also use the words gluing and sewing interchangeably in this paper.

Usually, CFT bootstrap is done with emphasis on 4-point sphere crossing or torus modular invariance. However in $d=2$, it is known that there is a broader structure underlying bootstrap where one views individual CFTs as solutions of a sewing consistency problem for correlators on general Riemann surfaces (with punctures). This has been worked out thoroughly for rational CFTs, where the sewing consistency \cite{MooreSeiberg, Sonoda} has a bulk gluing re-formulation in terms of compact Chern-Simons TQFTs in 2+1 dimensions \cite{WittenJones,FRS1,FRS5}. For irrational CFTs, while the boundary version of the all-genus bootstrap has been formulated some time ago by Teschner and collaborators \cite{PonsotTeschner,TeschnerNonrational}, the fact that there is a bulk TQFT underlying the gluing calculus \cite{Andersen,Andersen-Kashaev} has mostly remained a mathematical curiosity\footnote{See however the revival of this theory in its ``Virasoro TQFT" incarnation, in recent efforts to understand pure 2+1 d gravity \cite{CEZ1,CEZ2}.}. Recently, bootstrapping individual holographic CFTs from the bulk, was elevated to a philosophy about AdS$_3$ quantum gravity in \cite{Pathak, GayariWilsonTowers, KrishnanMitra}\footnote{See also earlier motivations in \cite{Vyshnav,Vaibhav1, Vaibhav2,Datar}.}. These papers aim to  understand aspects of black hole microstates \cite{Pathak, KrishnanMitra} as well as local bulk fields \cite{GayariWilsonTowers}, in terms of bulk Wilson line states and the TQFT gluing ``skeleton". This approach was further generalized to higher dimensional AdS/CFT pairs in \cite{CK} where it was proposed that the natural bulk TQFT skeleton is conformal BF theory. This immediately generalizes many of the lessons from AdS$_3$/CFT$_2$ to higher dimensions, with some interesting differences. One significant difference is that the stress tensor is no longer a descendant of the vacuum, and therefore (multi-)stress tensor composites can lead to non-trivial bulk curvature. A related observation is that the BF sewing skeleton provides a natural way to connect with spin-foam models of quantum gravity \cite{PerezSpinFoam}. 

In this paper, we will take the ``feeling" that AdS is an analytic continuation of the real world, seriously. So instead of viewing the CFT itself as the fundamental object, we will treat the gluing skeleton as the natural primitive. We will let the analytically continued gluing calculus dictate how the chips may fall once we are in the de Sitter regime. In particular, we will look for natural structures associated to the continued gluing calculus rather than force a boundary CFT into this new straitjacket. We will see that boundary correlators are less natural, and the natural objects to be bootstrapped are Wilson networks in 3-manifolds without boundaries, the most basic example being $S^3$. The continued skeleton also suggests a notion of positivity that is distinct from the conventional CFT notion of unitarity, as we discuss below.

These Wilson networks have a natural understanding in terms of observers, connecting in an intuitive way with the works of \cite{Aharonov,WittenCrossed,WittenObservers, CLPW} (see  \cite{Verlinde, CLP} for dS$_3$ discussions closer to us in spirit), but with also some differences. Our observers are Wilson lines and not worldlines added to an EFT. This is natural, because our formulation is more directly viewed as a microscopic formulation rather than as an EFT construct. The natural object we consider is a closed Wilson network, which includes interactions at trivalent junctions.

These networks can be cut into simpler pieces and reassembled along internal surfaces. Conformal blocks on the cuts, together with the continued gluing rules, provide the common kinematics. For each observer theory, the microscopic data to be bootstrapped includes the spectrum of observer lines, their interactions, the pairings used to join them, and a compatible vacuum closing. We propose to constrain these data by requiring that interactions summed over exchanged observers obey crossing, and that amplitudes of fixed framed observer networks agree under all admissible cuts and gluings. Sphere crossing and torus gluing constrain the same observer data, together with the microscopic vacuum closing. A crucial feature of closing is that it must be a well-defined linear functional on the span of admitted torus preparations, but need not be represented by a normalizable state in the ambient Virasoro TQFT. Its existence and domain are part of the bootstrap problem, so the non-normalizability noted in \cite{CEZ1,CEM} does not by itself rule out such a closing.

The construction admits a relational quantum mechanical interpretation, via a natural positivity condition. The continued gluing calculus has a discrete CRT operation, which provides a reality structure by conjugating and exchanging its chiral sectors \cite{CLS2,WittenBrasKets}. Combined with the reversal needed for gluing, CRT defines conjugate preparations. Joining a preparation to its conjugate across an $S^2$ cut in $S^3$ should give its squared norm, and we impose Gram positivity for arbitrary superpositions of admitted preparations. The resulting norms and overlaps then define a physical state space in which specified observer outcomes have normalized conditional probabilities. This gives the construction its relational character: observers are part of the process, and probabilities refer to their records without requiring a preferred global time. 

A simple example brings this framework into contact with de Sitter thermodynamics. An unknotted observer loop in $S^3$ has both torus and sphere descriptions: one can close its solid-torus neighborhood in an $S^3$, or one can join two arcs across an $S^2$ cut. For holographic theories\footnote{We expect the bootstrapped, positive theories to split into holographic and non-holographic examples. More on this, later. Together, we refer to these theories as Conformal Relational Theories (CRT).}, we specify an observer label without choosing a particular microstate, much as fixing the mass of a black hole leaves its microscopic state undetermined. Such observer configurations (including the empty ``vacuum" dS$_3$) need only emerge after coarse graining, as effective descriptions. The continued gluing calculus suggests an {\em effective} prescription for filling in the empty complementary solid torus, giving a manifestly nonnegative $S^3$ amplitude. In the semiclassical limit, its logarithm reproduces the Gibbons-Hawking entropy and the $-3\log S_{\dS}$ correction for empty de Sitter space. The same prescription gives the correct (reduced) horizon entropy and log correction in the presence of a conical defect. These results have both an entanglement and a statistical interpretation. The amplitude has a natural understanding in terms of a replica construction where one divides the sphere into two disks. Assuming that the replicas join smoothly at the boundary of the disk in the effective description (which we think of as a ``smooth horizon" approximation), the logarithm captures the entanglement entropy between the disks. The same construction also suggests interpreting the amplitude as an effective multiplicity of microscopic states compatible with the specified configuration. From this viewpoint, the smaller entropy of a conical defect has an explanation: specifying the defect restricts the ensemble of states.

For both the vacuum and conical defects, gluing the standard no-boundary Hartle-Hawking preparation to its conjugate across the $S^2$ cut reproduces the corresponding leading semiclassical amplitude. This suggests that the Hartle-Hawking wavefunction itself describes this ensemble at macroscopic resolution, with macroscopic expectation values reproduced by ensemble averages over these states. We also speculate that at fixed $\ell_{\dS}/G_N$ and large volume, Vilenkin's normalized tunneling state can be viewed as the Hartle-Hawking preparation conditioned on expansion.

Section~\ref{sec:skeleton} describes the analytic continuation of the ingredients and reality and framing conventions. Section~\ref{sec:positivity} formulates the observer bootstrap and positivity conditions, and explains the relational quantum interpretation. Section~\ref{sec:results} develops the two descriptions of the observer unknot, evaluates the thermodynamic amplitude, and discusses the connection with Hartle-Hawking. Section~\ref{sec:discussion} discusses broader directions: the notion of a Conformal Relational Theory (CRT, pun intended), existence of solutions to the bootstrap, the holographic nature of the construction, and generalizations to higher dimensions, among others.

\section{Analytic Continuation: Reality and the Spectrum}
\label{sec:skeleton}

\newcommand{\dsBlueAdd}[1]{{\hypersetup{citecolor=blue,linkcolor=blue}\color{blue}#1}}
\newcommand{\dsBlueDel}[1]{{\hypersetup{citecolor=blue,linkcolor=blue}\color{blue}\sout{#1}}}

The perspective we will adopt is that individual AdS$_3$/CFT$_2$ pairs are to be viewed as bootstrap consistent data obtained by demanding sewing consistency of amplitudes. Teichm\"uller TQFT \cite{VerlindeQT,KashaevQT,TeschnerQT,PonsotTeschner,Teschner,Andersen,Andersen-Kashaev} provides the universal kinematic Virasoro skeleton: characters and higher-point blocks, together with the Moore-Seiberg $F$-, $R$- and $S$-kernels relating conformal-block bases.  We call this collection the TQFT skeleton \cite{GayariKrishnan}. The Virasoro TQFT construction of Collier, Eberhardt and Zhang \cite{CEZ1,CEZ2} uses these data to associate amplitudes to admissible cobordisms and relates them to pure three-dimensional gravity. We use its blocks and kernels as the universal sewing calculus, drawing extensively on this construction and on Eberhardt's systematic treatment of Virasoro crossing transformations \cite{EberhardtCrossing}. We will however {\em not} try to interpret pure 3d gravity as a quantum theory, because of the presence of ensembles and wormholes. We instead expect it to emerge as an EFT in suitable limits of (classes of) {\em individual} bootstrapped quantum theories. 

The gluing skeleton is fixed once the central charge and normalization conventions are chosen.  An individual CFT additionally bootstraps a spectrum, multiplicities and junction coefficients.  Liouville provides a familiar continuum example, while the data of a compact holographic CFT are discrete.  Gluing consistency constrains these physical data. The skeleton provides the machinery for formulating the bootstrap problem. After continuation we will ask which observer spectra and interactions can be consistently glued into amplitudes for framed closed networks. 

\subsection{Kinematic Skeleton in AdS$_3$}
\label{sec:kinematics}

A character is the genus-one no-insertion conformal block associated with a primary representation.  It may be viewed as the closed trace of a Virasoro module in temporal quantization, or equivalently as the wavefunction of a solid-torus state on the boundary torus in bulk radial quantization \cite{Pathak}. We review some genus-one formulas below to introduce the notation, even though neither the skeleton nor the sewing problem is restricted to genus one. For the AdS$_3$ skeleton, the standard parametrization is
\beq
c = 1 + 6 Q^{2},
\qquad
Q = b + b^{-1},
\qquad
h(P) = \frac{c-1}{24} + P^{2}
     = \frac{Q^{2}}{4} + P^{2}.
\label{eq:cQ}
\eeq
For a generic Virasoro representation, the character and modular $S$-kernel are
\beq
\chi_{P}(\tau) = \frac{q^{P^{2}}}{\eta(\tau)},
\qquad
q=e^{2\pi i\tau},
\qquad
\Sbb_{P P'} = 2\sqrt{2}\,\cos(4\pi P P'),
\label{eq:char-S}
\eeq
while the vacuum row is
\beq
\rho_{0}(P)\equiv \Sbb_{0P}
=
4\sqrt{2}\,
\sinh(2\pi bP)\,\sinh(2\pi b^{-1}P).
\label{eq:rho0}
\eeq
The row index $0$ in $\Sbb_{0P}$ denotes the null-subtracted vacuum representation, and not the kernel \eqref{eq:char-S} at vanishing momentum. The vacuum transform is
\beq
\int_{0}^{\infty}\!dP\,\rho_{0}(P)\chi_{P}(\tau)
=
\chi_{P_{0}}(-1/\tau)-\chi_{P_{0}'}(-1/\tau)
\equiv\chi_{\rm vac}(-1/\tau),
\ \
P_{0}=\frac{iQ}{2},
\ \
P_{0}'=\frac{i(b-b^{-1})}{2}.
\label{eq:vac-transform}
\eeq
The vacuum row also provides the Plancherel weight: for a compact unitary modular-invariant $c>1$ CFT, the vacuum contribution in the dual torus channel governs the suitably averaged Virasoro primary density at large left and right weights through $\rho_0(P)\rho_0(\bar P)$ \cite{CardyMaloneyMaxfieldTsiares,MukhametzhanovZhiboedov}. Note that this is an asymptotic statement and applies also to CFT's with discrete spectra.

The standard fusion and modular kernels are meromorphic in the representation labels and admit continuation to generic complex central charge in $c\in\IC\setminus(-\infty,1]$, which includes the de Sitter ray below \cite{EberhardtCrossing,Roussillon}. We continue the block identities with their intermediate-label contours and any required residues\footnote{For example, a fusion transformation expresses an $s$-channel block in terms of $t$-channel blocks, schematically
$\mathcal F^{(s)}_{P_s}(z)
=
\int_{\mathcal C} dP_t\,
\mathbb F_{P_sP_t}\,
\mathcal F^{(t)}_{P_t}(1-z)$,
where external labels are suppressed and initially $\mathcal C=[0,\infty)$. As the central charge and representation labels are analytically continued, poles of the integrand move. To maintain analyticity, the contour is deformed so that these poles remain on the same side of it. Equivalently, the continued expression can be written on the original contour with additional residue contributions from poles that have crossed that contour. These give rise to discrete terms in the block expansion.}. The Moore-Seiberg relations are then inherited wherever the composed transforms exist by analytic continuation \cite{MooreSeiberg,Sonoda}\footnote{The Moore-Seiberg relations express consistency of successive channel changes. For instance, the so-called pentagon identity equates two sequences, involving two and three fusion moves, between the same decompositions of a five-point block. Since these expressions agree before continuation, their analytic continuations along the same parameter path also agree, with all contour deformations and residues included. The qualification ``wherever the composed transforms exist'' requires that the integrals over intermediate labels needed for these successive moves remain well defined. We will assume that this is true.}. This defines the kinematic sewing calculus needed here. 

\subsection{The de Sitter Slice}
\label{sec:slice}

Passing from AdS$_3$ to the proposed dS$_3$ theory involves two distinct steps. First, we analytically continue the central charge and the universal sewing kernels. We then ask which observer data satisfy sewing consistency and positivity on spherical cuts. This subsection describes the continued kinematics and its reality structure.

\subsubsection{AdS$_3$ Reality Structures}
\label{sec:ads-reality}

On the AdS$_3$ slice the two chiral halves carry the same real central
charge,
\beq
c=\bar c=1+6Q^{2},
\qquad
h=\frac{Q^{2}}{4}+P^{2},
\qquad
\bar h=\frac{Q^{2}}{4}+\bar P^{2}.
\label{eq:ads-labels}
\eeq
The towerwise adjoint is the usual,
\bea
L_n^\dagger=L_{-n},
\qquad
\bar L_n^\dagger=\bar L_{-n}, \label{CFTHerm}
\eea
which makes $L_0$ and $\bar L_0$ separately Hermitian.  Their eigenvalues on nonzero-norm weight states therefore obey\footnote{Unitarity of the physical highest-weight sectors further imposes $h,\bar h \ge 0$, but that is not our focus here. Note also  that $P^{2},\bar P^{2}$ can be negative.}
\beq
h,\bar h\in\IR
\qquad\Longleftrightarrow\qquad
P^{2},\bar P^{2}\in\IR.
\label{eq:ads-slice}
\eeq
We will denote the tower-wise antilinear anti-automorphism above\footnote{$\Theta_{\rm tw}$ is simply the usual Hermitian conjugation in 2D CFT, the $\dagger$ in \eqref{CFTHerm}. But since we will have much to say about closely related variants, we will reserve $\dagger$ for the crossed star introduced later, and use $\Theta_{\rm tw}$ for the conventional CFT adjoint. To remind the reader: an anti-automorphism reverses the order of multiplication, while an automorphism does not.} by
$\Theta_{\rm tw}$:
\beq
\Theta_{\rm tw}(AB)=\Theta_{\rm tw}(B)\Theta_{\rm tw}(A),
\qquad
\Theta_{\rm tw}(L_n)=L_{-n},
\qquad
\Theta_{\rm tw}(\bar L_n)=\bar L_{-n},
\qquad
\Theta_{\rm tw}^2=1.
\label{eq:thetaT-antilinear-antiautomorphism}
\eeq
Taking the radial-quantization adjoint of a primary ket gives a bra whose left and right weights are obtained by conjugating each weight separately,
\beq
\Theta_{\rm tw}:\quad (h,\bar h)\longmapsto (h^*,\bar h^*).
\label{eq:thetaT-sector-action}
\eeq
There is also an antilinear automorphism $\Theta$ of the doubled Virasoro algebras, exchanging the two chiral algebras and preserving the order of products.  We use it as the algebraic representative of CRT\footnote{We will see later that our use of CRT is adapted to bulk cutting and gluing: it relates a cut state to its conjugate on an oppositely oriented copy of the cut. In our sewing description this exchanges the two chiral sectors and conjugates their labels and sewing parameters. This is the analogue of Witten's operation $\mathcal T$, which reverses the orientation assigned to space and complex conjugates the wavefunction \cite{WittenBrasKets}. He explicitly notes that for closed universes, there is a case for calling $\mathcal T$ CRT. We adopt the name CRT in this closed-universe sense for the analogous operation on our cuts.}:
\beq
\Theta(AB)=\Theta(A)\Theta(B),
\qquad
\Theta(L_n)=\bar L_n,
\qquad
\Theta(\bar L_n)=L_n,
\qquad
\Theta^2=1.
\label{eq:theta-ads-generators}
\eeq
Its action on a generic doubled sector is
\beq
\Theta:\ 
\mathcal V_h\otimes\overline{\mathcal V}_{\bar h}
\longrightarrow
\mathcal V_{\bar h^*}\otimes\overline{\mathcal V}_{h^*},
\qquad
(h,\bar h)\longmapsto(\bar h^*,h^*).
\label{eq:theta-ads-sector-action}
\eeq
Thus $\Theta_{\rm tw}$ and $\Theta$ have different roles.  The former is the towerwise adjoint of AdS radial quantization.  The latter is the CRT operation relating the two chiral factors.  On the product-real AdS slice, $\Theta$ exchanges the two weights and hence sends the spin $s=h-\bar h$ to $-s$.

This distinction becomes essential at complex central charge.  A towerwise antilinear adjoint conjugates the central charge and therefore does not close within a single Virasoro algebra when $c\neq c^*$. The tower-exchanging CRT operation can survive because it exchanges
${\rm Vir}_{c}$ with ${\rm Vir}_{c^*}$.

\subsubsection{Continuation of the Central Charge}
\label{sec:continuation}

By analytic continuation we mean continuing the universal sewing identities separately in the two chiral sectors, treating their central charges and representation labels as independent complex parameters. We then select the reality condition $\bar c=c^*$ required by the tower-exchanging CRT involution. Note that this choice of real slice is distinct from the holomorphic continuation of the AdS restriction $\bar c=c$.

We will adopt a notation inspired by the complex-Liouville string \cite{CEM,CLS2} to describe the dS$_3$ skeleton:
\beq
c=13+i\lambda,
\qquad
\bar c=c^{*}=13-i\lambda,
\qquad
\Im c=\frac{3\ell_{\dS}}{2G_{N}},
\qquad
S_{\dS}= S_{\rm GH}\equiv \frac{\pi}{3}\Im c.
\label{eq:conj-c}
\eeq
Here $\lambda>0$, and $S_{\rm GH}$ denotes the leading semiclassical Gibbons-Hawking entropy. A useful parametrization is
\beq
b=e^{-i\pi/4}\sqrt{\beta},
\qquad
0<\beta<1,
\qquad
\lambda=6(\beta^{-1}-\beta),
\label{eq:ds-beta-parametrization}
\eeq
with the semiclassical limit as $\beta\to0$.  In this parametrization
\beq
S_{\dS}=2\pi\left(\beta^{-1}-\beta\right).
\label{eq:SdS-beta}
\eeq
The characters, conformal blocks and Moore-Seiberg kernels are evaluated at the continued central charges.  The momentum variables remain complex coordinates,
\[
h=\frac{c-1}{24}+P^{2},
\qquad
\bar h=\frac{c^*-1}{24}+\bar P^{2},
\qquad
(P^{2},\bar P^{2})\in\IC^{2}.
\]
The intermediate-momentum contour can remain real wherever admissible, but this does not restrict the general representation labels to that contour. With $\bar c=c^*$, the reality condition on observer labels will be specified in Section~\ref{sec:reality}.

An aside: Some features of the sewing calculus that we use below, remain valid when $\bar c = c^*$ without the further demand that $\Re \ c = 13$. But classical dS$_3$ Einstein gravity has purely imaginary central charge, and the quantum correction is usually taken to be $13$ \cite{CotlerJensenMaloney}. We will report elsewhere \cite{GMM} that the positivity condition in continued generalized minimal models also favors the line $\Re \ c=13$. On this line, the parametrization \eqref{eq:ds-beta-parametrization} gives $b^2=-i\beta$, so $q=e^{i\pi b^2}=e^{\pi\beta}$ is real and positive. For such $q$, the compact $*$-structure on $U_q(\mathfrak{sl}_2)$ leads to the adjoint braiding relation \cite{NeshveyevTuset, StirlingWu} that naturally emerges in our physical picture. For these reasons, we will restrict ourselves to $\Re \ c = 13$ in this paper.

\subsubsection{The CRT Involution and the Crossed Star}
\label{sec:conjugations}

The doubled algebra ${\rm Vir}_{c}\oplus{\rm Vir}_{c^{*}}$ admits an antilinear CRT automorphism and an antilinear anti-automorphism that we call the crossed star. The CRT automorphism relates the two chiral sewing sectors and provides the conjugation used in the physical pairings defined by adjoint gluing of Section~\ref{sec:spherical-positivity}. We also introduce the crossed star, which combines CRT with reversal of modes and operator order. This combined operation is the algebraic counterpart of the network adjoint used in Section~\ref{sec:spherical-positivity}: linear sewing reversal exchanges inputs and outputs, while CRT provides conjugation and exchanges the chiral sectors. Both exchange the two Virasoro towers,  but the crossed star reverses the order of products as well. In the complex Liouville string \cite{CLS2}, the crossed star exchanges the Virasoro generators of the two Liouville theories at fixed worldsheet chirality. Here we use the same algebraic rule to exchange the two Virasoro towers of opposite chirality on an internal cut.

\begin{lemma}[Crossed Star \cite{CLS2}]
\label{lem:unique-star}
For $\bar c=c^*$, the following grading-reversing\footnote{Grading is the organization of the Virasoro algebra by mode number, as encoded by
\(
[L_0,L_n]=-nL_n.
\)
A graded operation respects this mode or level organization rather than mixing arbitrary \(L_n\)'s. Grading-reversing means that the degree-$n$ subspace is mapped to the degree-$(-n)$ subspace.} antilinear anti-automorphism of ${\rm Vir}_{c}\oplus{\rm Vir}_{c^{*}}$ is compatible with the Virasoro commutation relations and squares to the identity:
\beq
(L^{+}_{n})^{\dagger}=L^{-}_{-n},
\qquad
(L^{-}_{n})^{\dagger}=L^{+}_{-n}.
\label{eq:crossed-adjoint}
\eeq
\end{lemma}

\noindent
Here $(aA)^\dagger=a^*A^\dagger$ and
$(AB)^\dagger=B^\dagger A^\dagger$.  Antilinearity conjugates the central term, while mode reversal and reversal of products give the required commutator signs.  For $\Im c\neq0$, this rule exchanges the conjugate towers. We write $\dagger$ for this algebraic crossed star. Its role in sewing is to describe the reversal of insertions.

It is convenient to introduce
\beq
M_{n}=L^{+}_{n}+L^{-}_{n},
\qquad
K_{n}=i(L^{+}_{n}-L^{-}_{n}),
\label{eq:MK-def}
\eeq
for which
\[
M_n^\dagger=M_{-n},
\qquad
K_n^\dagger=K_{-n}.
\]
Their brackets are
\beq
\begin{aligned}
\relax[M_{n},M_{m}]&=(n-m)M_{n+m}+26\,a_{n}\delta_{n+m,0},\\
[K_{n},K_{m}]&=-(n-m)M_{n+m}-26\,a_{n}\delta_{n+m,0},\\
[M_{n},K_{m}]&=(n-m)K_{n+m}-2\lambda\,a_{n}\delta_{n+m,0},
\end{aligned}
\qquad
a_{n}=\frac{n(n^{2}-1)}{12}.
\label{eq:MK-brackets}
\eeq
In particular,
\beq
M_{0}=L_{0}^{+}+L_{0}^{-},
\qquad
K_{0}=i(L_{0}^{+}-L_{0}^{-})
\label{eq:cartan}
\eeq
are invariant under the crossed star (algebraically self-adjoint), while
$J=L_0^+-L_0^-=-iK_0$ is anti-self-adjoint.

\begin{lemma}[The CRT Involution]
\label{lem:theta} For $\Im c\neq0$, an antilinear, mode-preserving Lie-algebra automorphism of ${\rm Vir}_{c}\oplus{\rm Vir}_{\bar c}$ that maps generators to generators exists only when $\bar c=c^{*}$, in which case it exchanges the two towers.  A standard representative\footnote{An operator $\Theta$ acting on states induces a map on operators by $X\longmapsto \Theta X\Theta^{-1}$. Thus the notation $\Theta(L_n)=Q_n$ can be also written as $\Theta L_n\Theta^{-1}=Q_n$.  Since $\Theta^2=1$, this may also be written as $\Theta L_n\Theta=Q_n$. } is
\beq
\Theta L^{\pm}_{n}\Theta^{-1}=L^{\mp}_{n},
\qquad
\Theta\ \hbox{antilinear},
\qquad
\Theta^{2}=1.
\label{eq:theta-def}
\eeq
\end{lemma}

\noindent
In the basis \eqref{eq:MK-def},
\beq
\Theta M_{n}\Theta^{-1}=M_{n},
\qquad
\Theta K_{n}\Theta^{-1}=K_{n}.
\label{eq:theta-MK-action}
\eeq

\begin{remark}[The Crossed Star as a $\Theta$-Twisted  Reversal]
\label{rem:star-theta}
Let $r$ be the linear map defined on generators by
\beq
r(L^{\pm}_{n})=L^{\pm}_{-n}
\label{eq:mode-reflection}
\eeq
and extended to products by $r(AB)=r(B)r(A)$. This product-reversal makes it an anti-automorphism.  Then
\beq
\dagger=\Theta\circ r=r\circ\Theta.
\label{eq:star-theta-r}
\eeq
Thus the crossed star combines CRT with reversal of modes and operator order. For observer networks, $r$ exchanges inputs and outputs using the bilinear gluing pairings. Combining this reversal with CRT gives the network adjoint used in Section~\ref{sec:spherical-positivity}.
\end{remark}

\subsection{Paired Observer Sectors and Bootstrap Data}
\label{sec:reality}

The algebraic CRT operation above, acts on a generic doubled label by\footnote{For a primary $v$ of weights $(h,\bar h)$, the tower exchange and antilinearity of $\Theta$ give $L_0^+\Theta v=\Theta L_0^-v=\bar h^*\Theta v$ and $L_0^-\Theta v=\Theta L_0^+v=h^*\Theta v$. (Note that since $\Theta$ preserves mode numbers, $\Theta v$ is also a primary.)}
\beq
(h,\bar h)\longmapsto(\bar h^*,h^*).
\label{eq:conjugate-pairing}
\eeq
Its fixed locus is
\beq
\bar h=h^*,
\qquad\hbox{equivalently}\qquad
\bar P^2=(P^2)^* .
\label{eq:reality-slice}
\eeq
A CRT-invariant spectrum need only be closed under \eqref{eq:conjugate-pairing}. But for the observer bootstrap of Section~\ref{sec:bootstrap}, we choose each elementary observer sector on the CRT fixed locus. This replaces the real spectral slice used before continuation, but still leaves two real parameters per observer sector. These parameters describe the kinematically available observer labels: neither the integration contours appearing in the continued kernel identities nor the observer spectrum selected by a bootstrap solution need to coincide with this two-dimensional locus.

This choice provides a chiral label and its conjugate for each elementary observer sector. Note that while it is a natural spectral input to the full sewing problem, it is not a consequence of a positive norm on the continued modules. Its utility will become clearer, as we proceed. Later, we will require the pairing defined by adjoint gluing of observer preparations across spherical cuts to be positive semidefinite.

We can parametrize the weights of a paired observer sector $x$ by two real quantities,
\beq
\Delta_x\equiv h_x+h_x^*=2\Re h_x,
\qquad
\kappa_x\equiv i(h_x-h_x^*)=-2\Im h_x,
\qquad
h_x=\frac{\Delta_x-i\kappa_x}{2}.
\label{eq:pair-channel-charges}
\eeq
They are the eigenvalues of the star-invariant zero modes $M_0$ and
$K_0$. For $c=13+i\lambda$,
\beq
\Delta_x=1+2\Re P_x^2,
\qquad
\kappa_x=-\frac{\lambda}{12}-2\Im P_x^2 .
\label{eq:DK-of-P}
\eeq

The quantities $\Delta_x$ and $\kappa_x$ label observer sectors in the sewing calculus. Note that a direct identification with the AdS notions of scaling dimension and spin is not meaningful. Exchanging the two weights without conjugation gives $(h_x^*,h_x)$, with coordinates $(\Delta_x,-\kappa_x)$, generally a different sector. CRT itself fixes $(h_x,h_x^*)$, while momentum reflection $P_x\mapsto-P_x$ preserves the weight.

We use $\sigma_{\obs}$ to denote the spectrum of paired observer sectors, including the spectral measures used in gluing. We will not try to determine  $\sigma_{\obs}$ in this paper, and will allow that it may be discrete, continuous, or mixed: the reader can think of a discrete spectrum for concreteness. For simplicity, we assume one species for each observer label, but this can in principle be relaxed. The local observer data are\footnote{We use the word ``local" to distinguish this data from more global operations, like cut pairings and closing. There is no implication that the theory is a local field theory.}
\beq
\begin{aligned}
\mathsf D_{\rm loc}=\bigl(\sigma_{\obs},\{B_x\},\{C_{xyz}\},\,
x\mapsto x^\vee\bigr).
\end{aligned}
\label{eq:observer-data}
\eeq
For each observer label $x$, we specify the label $x^\vee$ carried by the line when we reverse its orientation. The two-point block requires $h_{x^\vee}=h_x$ and $\bar h_{x^\vee}=\bar h_x$,\footnote{An oriented observer arc in a three-ball meets its boundary sphere at two punctures, labelled $x$ and $x^\vee$. Choose a complex coordinate on the boundary sphere in which the two punctures lie at $0$ and $\infty$. Since $r(L_0)=L_0$, the two-point Ward identity lets us evaluate $L_0$ at either end of the bilinear block. On primary states this gives $h_x$ times the block at one end and $h_{x^\vee}$ times the same block at the other. The argument applies separately in each chiral sector. This argument needs the bilinear two-point block used to join observer lines, but does not require the corresponding arc to be admitted as a finite-norm cup preparation.} so line reversal preserves the signed framing weight $\kappa_x$. (We will discuss line and bulk framings in the next subsection.) We assign a nonzero two-point normalization $B_x$ to each observer label and a coupling $C_{xyz}$ to each trivalent junction. A junction contributes $C_{xyz}$ times its (left-right paired) Virasoro block, while joining two junctions along an internal line of label $x$ introduces the inverse normalization $B_x^{-1}$. A {\em cup} is the operation that prepares an $x,x^\vee$ pair from empty observer input \cite{EGNO}. When the theory admits a microscopic identity junction $C_{\mathbf1;x}=B_x$ and permits erasure of its identity leg, the resulting arc is a cup preparation. In the absence of such a junction, whether the cup exists depends on the admitted preparations in the microscopic bootstrapped theory. We will not require the identity to (necessarily) belong to the microscopic observer spectrum, nor do we require the pair-creation arc to be admitted as a finite-norm microscopic preparation. We choose the normalization of each observer species consistently with line reversal and CRT: reversing a line maps the chosen basis for $x$ to that for $x^\vee$, and CRT complex-conjugates its numerical coefficients. In these conventions, compatibility of the two-point pairing with line reversal and CRT requires $B_{x^\vee}=B_x\in\mathbb R\setminus\{0\}$. Here $r$ transports the local coordinates and ribbon framings without an additional braid or twist.

Each candidate theory specifies a class $\mathfrak C$ of observer processes and preparations, closed under the cuts, gluings and adjoints admitted in that theory. An admitted observer network in a three-dimensional region $M$ with boundary $\Sigma$ prepares a state on $\Sigma$. In a given gluing basis, this state is a linear combination, or spectral integral, of tensor products of Virasoro blocks at $c$ and $c^*$. Its coefficients are determined by the network, the observer data and the continued gluing rules. Gluing two such regions requires pairing the states prepared on the oppositely oriented copies of $\Sigma$.\footnote{In other words, there are two pairs in the story: one pair on each side of the cut. A crucial difference between a CFT and what we will call a CRT (Conformal Relational Theory) is basically about the choices of pairings among these pairs.} We glue blocks across a cut using a bilinear gluing pairing, continuing the coefficients and contour prescriptions from Sec.~2.3 of \cite{CEZ1} wherever the resulting gluing is well-defined. The bilinear continuation does not transport the AdS Hermitian structure: complex conjugation enters through the network adjoint discussed in Section~\ref{sec:spherical-positivity}. Cut states and sewing identities may be distributional. Norms, Gram positivity and normalized probabilities in our discussions refer to admitted preparations with finite physical gluing pairings (delta-function-normalized families are treated through suitable wave packets). Any physical pairing on the admitted preparations that is not fixed by these continued gluing rules is part of the bootstrap problem, subject to gluing consistency and positivity. For example, when the theory admits an arc of discrete label $x$ as a finite-norm preparation, its norm is among the quantities the bootstrap must determine. The existence of the two-point block used for gluing does not by itself imply that this arc is an admitted physical preparation. We will see later that the pairings are closely related to the existence of the torus closing that we discuss below. At each puncture of type $x$, gluing also includes the scalar factor $B_x^{-1}$.

Gluing in the empty complementary solid torus in $S^3$ defines a linear functional $\Lambda_{\emptyset}$ on the observer preparations on an unpunctured torus. We call it the (microscopic) \emph{torus vacuum closing}: schematically, $\Lambda_{\emptyset}(\Phi)=L_{\emptyset}(\mathcal S\Phi)$, where $\mathcal S$ implements the meridian-longitude exchange required for gluing to $S^3$ at the specified framings, and $L_{\emptyset}$ evaluates the empty filling in the complementary channel. Thus $\Lambda_{\emptyset}$ includes both the cycle exchange and the empty filling, whose evaluation need not be represented by a normalizable torus state. When a torus cut has punctures, we can first sew on a layer in which the observer lines continue through the punctures as prescribed by the network. We extend this layer until only an empty solid torus remains to be filled. The resulting preparation is on an unpunctured torus, so we can close it with the same $\Lambda_{\emptyset}$. These decorated gluings must themselves be compatible with the one-point modular move.

We take sphere and torus gluings as basic, without introducing independent closing data at each higher genus. The motivation comes from the Moore-Seiberg-Sonoda sewing arguments \cite{MooreSeiberg,Sonoda}: changes of sewing decomposition on surfaces of arbitrary genus are generated by fusion moves on four-punctured spheres and modular moves on once-punctured tori, together with braiding and twists. Their consistency relations suggest that compatibility with these elementary gluings should ensure compatibility with their higher-genus compositions. We expect an analogous sufficiency statement for our continued case, but we will not try to prove it. 

We use $\mathsf D$ to denote the local data, the physical pairings and the compatible torus vacuum closing. These data are specified on the class $\mathfrak C$ of admitted processes and preparations. The same pairing is used whenever the same marked cut recurs. When an amplitude can be assembled by spherical gluings as well as using $\Lambda_{\emptyset}$, the two results should agree.

The identity label (which we will also loosely refer to as the vacuum) has weights $(0,0)$ and momentum $P_{\rm vac}=iQ/2$.\footnote{We will be relatively agnostic about the spectrum in this paper, but will come back to it in future work \cite{GMM}. For {\em holographic} CRTs, we expect an exponential density of states that can be labeled by a {\em macroscopic} identity label, but we will not demand the existence of a microscopic identity. We will comment more about this, later. The discrete GMM examples discussed in \cite{GMM} do contain a microscopic identity.} Of course, as a label, its character is a part of the continued skeleton and includes the vacuum null subtraction, whereas $P=0$ is the generic-module threshold $h=(c-1)/24$. 

We will view the ``minus" sector as the CRT-conjugate copy of the plus-sector gluing construction, including its sewing parameters. With $q$ in the plus sector and $q^*$ (or equivalently the upper-half-plane modulus $-\tau^*$) in the minus sector,
the characters satisfy
\beq
\chi^-_x(q^*)=\overline{\chi^+_x(q)},
\qquad
\chi^+_x(q)\chi^-_x(q^*)=|\chi^+_x(q)|^2 .
\label{eq:paired-characters}
\eeq
The minus character has the conjugate weight and central charge, both series converge for $|q|<1$. It is important to note that this nonnegative character product does {\em not} make the doubled highest-weight module a positive Hilbert space: for a unit-normalized simultaneous highest-weight vector $v$ of weights $(h,h^*)$, the crossed-star Gram matrix of $L_{-1}^+v,L_{-1}^-v$ is
\beq
\begin{pmatrix}
0&2h^*\\
2h&0
\end{pmatrix},
\label{eq:crossed-descendant-gram}
\eeq
with eigenvalues $\pm2|h|$ \cite{CLS2}. For the vacuum, the states $L_{-2}^+v,L_{-2}^-v$ have off-diagonal entries $c^*/2,c/2$ and zero diagonal entries, again giving an indefinite pairing. Note however, that descendants remain part of the block calculus, even after the analytic continuation. This means that we will have to look elsewhere for notions of positivity and a meaningful formulation of (relational) quantum mechanics (Section~\ref{sec:spherical-positivity}). 

\subsection{Framing: Before and After Continuation}
\label{sec:spin-framing}

It turns out that the role of $\kappa_x$ is tied to the framing of an observer Wilson line, which we now discuss. In the three-dimensional skeleton, a Wilson line is equipped with a nonvanishing transverse direction along its path, or equivalently it can be viewed as being thickened to a narrow ribbon. The ribbon can carry twist even when its central curve is unchanged. For a closed loop, framings differ by an integer number of such full twists\footnote{A full twist is also meaningful for an open ribbon with fixed endpoint framings: a $2\pi$ turn preserves those endpoint directions.}. Choosing a reference framing specifies zero twist -- adding one positive twist multiplies the amplitude by an observer sector-dependent factor ${\rm Tw}_x$ \cite{CEZ1}. 

A full ribbon twist is represented at the corresponding puncture\footnote{On a transverse cut through the line, the ribbon framing specifies a tangent direction at the puncture, fixing the angular origin of a local complex coordinate $z$. Following a full ribbon twist rotates this direction through $2\pi$. The Virasoro Ward identity represents an infinitesimal rotation $z\mapsto z+i\,\delta\varphi\,z$ by $1+i\,\delta\varphi\,L_0$, where $L_0=(2\pi i)^{-1}\oint dz\,zT(z)$. Exponentiating gives $U(\varphi)=e^{i\varphi L_0}$, with this sign convention defining the positive twist. Although the coordinate frame returns to itself after a full turn, the conformal block can acquire nontrivial monodromy \cite{EberhardtCrossing}.} by $e^{2\pi iL_0}$. Since the descendant weights differ from $h$ by integers, this acts on the entire chiral module by $\theta_h=e^{2\pi i h}$. The opposite twist gives $\theta_h^{-1}$. The two chiral factors have opposite orientations, so a unit change of line framing acts on an AdS$_3$ sector by
\beq
{\rm Tw}^{\rm AdS}_x
=\theta_{h_x}\theta_{\bar h_x}^{-1}
=e^{2\pi i(h_x-\bar h_x)}.
\label{eq:ads-framing-twist}
\eeq
For real weights, this is the phase associated with the spin $s_x=h_x-\bar h_x$. An ordinary bosonic local CFT primary has $s_x\in\IZ$, making its doubled line twist trivial\footnote{For fermionic fields, half-integer spin instead gives a minus sign under a $2\pi$ rotation. Fermionic CFTs account for these signs through spin structures and fermion parity in their sewing rules.}. But note that this restriction comes from CFT locality -- the framed sewing skeleton itself allows nontrivial twists and it will be important below.

After continuation, a paired observer sector has
$\bar h_x=h_x^*$, and the same framing operation gives
\beq
{\rm Tw}_x
=e^{2\pi i(h_x-h_x^*)}
=e^{2\pi\kappa_x}>0.
\label{eq:continued-framing-twist}
\eeq
The spin phase has become a positive real multiplier. We therefore call $\kappa_x$ the \emph{signed framing weight}: adding $n$ twists multiplies the amplitude by $e^{2\pi n\kappa_x}$. The framing dependence of (an amplitude containing) the bulk Wilson line thus follows from the monodromy of the two blocks at a puncture where the line meets a cut, and is fixed by $\kappa_x$.

These framing factors are compatible with the conjugate pairing of the two sectors. At the chiral level,
\beq
\overline{\theta_h}
=e^{-2\pi i h^*}
=\theta_{h^*}^{-1}.
\label{eq:chiral-twist-schwarz}
\eeq
Thus complex conjugation reverses the handedness of a twist and
conjugates its weight. With the minus sector on the reflected
framing, the doubled multiplier is
${\rm Tw}_x=\theta_{h_x}\theta_{h_x^*}^{-1}
=|\theta_{h_x}|^2$, in agreement with
\eqref{eq:continued-framing-twist}.

At the operator level, the doubled twist is
\beq
\mathsf T
=\exp\!\left[2\pi i(L_0^+-L_0^-)\right]
=e^{2\pi K_0}.
\label{eq:doubled-twist-operator}
\eeq
On a paired observer sector $x$, $\mathsf T$ acts by the scalar ${\rm Tw}_x$. Using the crossed star and the CRT, we find
\beq
\mathsf T^\dagger
=\exp\!\left[-2\pi i(L_0^--L_0^+)\right]
=\mathsf T,
\qquad
\Theta\mathsf T\Theta^{-1}=\mathsf T.
\label{eq:crossed-twist-adjoint}
\eeq
Conjugation of $i$ and exchange of the two towers lead to compensating signs. It follows that inserting the opposite twist (rotation by $-2\pi$ rather than $2 \pi$) at fixed labels gives $\mathsf T^{-1}$. When we take the adjoint of a preparation, the crossed star acts on the twist insertion and leaves it unchanged, $\mathsf T^\dagger=\mathsf T$. Gluing the preparation to its adjoint across an $S^2$ cut therefore gives one factor of ${\rm Tw}_x$ on each side for a twist on a line of label $x$, multiplying the squared norm by $({\rm Tw}_x)^2$ (Section~\ref{sec:spherical-positivity}).

The coupling $C_{xyz}$ is defined for a fixed ordering of the three labelled lines at a junction and fixed ribbon framings \cite{FRS1}. The adjoint junction is written with the reversed ordering $(z^\vee,y^\vee,x^\vee)$ and the framings inherited from the original junction, without adding a braid or twist. This reversal of the displayed order is not supposed to imply that the lines have been braided: an actual exchange of two lines is a separate operation and carries the corresponding braid factor.

There is also a bulk framing prescription for the three-manifold, separate from the framings of its Wilson lines: CS theory amplitudes depend on this framing, which contributes a factor independent of the observer labels \cite{WittenJones}. In the convention of \cite{CEZ1}, increasing the bulk framing by one unit multiplies the chiral amplitude by $a(c)$, where
\beq
a(c)=e^{\pi i c/12},
\qquad
\overline{a(c)}
=e^{-\pi i c^*/12}
=a(c^*)^{-1}.
\label{eq:bulk-framing-schwarz}
\eeq
The oppositely oriented factors cancel when $c=\bar c$ is real. For the continued pair $\bar c=c^*=13-i\lambda$, they instead give
\beq
{\cal A}_{\rm fr}
=e^{\pi i(c-\bar c)/12}
=|a(c)|^2
=e^{-\pi\lambda/6}.
\label{eq:doubled-framing-anomaly}
\eeq
Conjugate doubling therefore retains a nontrivial positive bulk framing factor. 

We fix the reference bulk framing of $S^3$ by the genus-one Heegaard gluing represented by a single $S$-move, with the kernel normalization in \eqref{eq:char-S} and \eqref{eq:rho0} and no additional bulk-framing multiplier \cite{WittenJones}. This convention is analytically continued together with the kernels. The observer unknot is in its Seifert zero framing, with vanishing self-linking. The spherical and torus gluings used in Section~\ref{sec:results} are compared at these same framings. We will be able to make successful comparisons with gravity using these ``canonical" choices of framing. 

We will retain line and bulk framings as additional microscopic data of our observables. In the semiclassical interpretation, energy and angular momentum are encoded by the CRT-fixed observer label: in particular, Section~\ref{sec:results} reproduces the leading horizon entropies of both nonrotating and rotating defects at the same reference framings. A framing change at fixed labels therefore specifies a different framed ``quantum gravity" observable, while preserving the semi-classical macroscopic charges. The microscopic ribbon-twist multiplier is consequently distinct from the spin phase of an Einstein-gravity particle. We will not try to give a microscopic interpretation for it in this paper, but we suspect that it (and its relationship with braiding) will be important in developing the relational quantum mechanics of observers that we discuss later. {\em En passant}, let us also mention that our primary commitment in this paper is to the continued skeleton which is a non-perturbative object, and {\em not} to the semi-classical translation between Einstein gravity and Chern-Simons theory. 

Both line and bulk framing data must be tracked in the gluing transformations, whose CRT covariance we examine next.

\subsection{CRT Covariance of the Continued Gluing Skeleton}
\label{sec:crt-sewing}

An internal cut of the geometry has a labelled puncture wherever an observer Wilson line meets it. At the cut, we expand the state prepared by the network in tensor products of Virasoro blocks, one at $c$ and one at $c^*$. With the puncture labels and ordering, orientations, local coordinates and framings fixed, we call the block basis associated with a choice of gluing channel a \emph{presentation} $\mathcal C$ \cite{CK}. The internal representation labels index the blocks in this basis.

CRT acts antilinearly on the cut state and exchanges its two chiral sectors. We can write a basis element in $\mathcal C$ as $A\otimes\overline B$, where $A$ and $B$ are Virasoro blocks at $c$. A bar denotes the corresponding block at $c^*$ in the same gluing channel with conjugate labels and local coordinates. With the $c$ factor written first, CRT sends $A\otimes\overline B$ to $B\otimes\overline A$. The images of the basis elements of $\mathcal C$ form the conjugate presentation $\mathcal C^\Theta$ on the oppositely oriented marked copy of the cut, with corresponding punctures identified and local coordinates conjugated. A change of channel re-expands each block pair. We will first check that conjugating the re-expansion at $c$ gives the corresponding re-expansion at $c^*$.

The conjugation of the blocks follows directly from their descendant expansion, which for a four-point sphere block takes the form
\beq
\mathcal F^{(c)}_h[\mathbf h](z)
=z^{h-h_1-h_2}\sum_{N=0}^{\infty}
a_N(c,h,\mathbf h)\,z^N,
\qquad a_0=1.
\eeq
Here $\mathbf h=(h_1,h_2,h_3,h_4)$ are the external weights at $0,z,1,\infty$, respectively, $h$ is the intermediate weight in the channel fusing the first two insertions, and $N$ is the descendant level. At generic weights, the coefficients in this series are rational functions of the internal and external weights and the central charge, with real numerical coefficients in the standard normalization \cite{EberhardtCrossing}. Thus, conjugating the expansion coefficients is equivalent to conjugating the weights and central charge. For a four-point sphere block, with external weights $\mathbf h$, this gives
\beq
\overline{\mathcal F^{(c)}_h[\mathbf h](z)}
=\mathcal F^{(c^*)}_{h^*}[\mathbf h^*](z^*).
\label{eq:block-schwarz}
\eeq
Here the branch of $\log z$ is conjugated\footnote{The point is that because blocks are not  single-valued (e.g., note that $h-h_1-h_2$ need not be an integer) and require a branch specification to be fully specified, we need to also specify how the conjugate branch is picked, for the conjugate block to be fully specified. A prefactor $z^\alpha=\exp(\alpha\log z)$ depends on the chosen branch of the logarithm. If $\log z=\ln r+i\theta$, where $\theta$ includes any winding around the origin, the conjugate block uses $\ln r-i\theta$ as the logarithm of $z^*$. With this choice, $\overline{z^\alpha}=(z^*)^{\alpha^*}$. Thus, complex conjugation reflects the continuation path as well as its endpoint.} along with $z$. The same argument applies to blocks obtained by sewing more three-point pieces. We write $\Theta_{\mathcal C}^{\rm blk}$ for this antilinear map from the plus-sector blocks in $\mathcal C$ to the minus-sector blocks in $\mathcal C^\Theta$. It exchanges $L_n^+$ and $L_n^-$ at fixed mode number, as in \eqref{eq:theta-def}. Applying CRT twice restores the original labels, branches and presentation.

\paragraph{Conjugating a change of channel.} Consider a spherical cut met by four observer lines. A fusion move re-expands a given block in a channel where a different pair fuses first. Suppressing the external labels, the presentation change is implemented by the kernel 
\beq
\mathcal F^{(s)}_{P_s}(z)
=\int_{\Gamma}\!dP_t\,
\mathbb F^{(c)}_{P_sP_t}\,
\mathcal F^{(t)}_{P_t}(1-z)
+\mathcal R_{P_s}(z).
\label{eq:continued-fusion}
\eeq
The contour $\Gamma$ and residue contribution $\mathcal R$ are those mentioned in the footnote in Section~\ref{sec:kinematics}. We use the standard block normalization with measure $dP_t$.\footnote{In Racah-Wigner normalization the measure is $\rho_0(P_t)dP_t$, with the corresponding redefinition of the blocks and kernel \cite{PonsotTeschner,EberhardtCrossing}.} For $b>0$ and real momenta, the $s$- and $t$-channel blocks are both real on $0<z<1$ in our normalization. Conjugating the fusion relation therefore gives an expansion of the same $s$-channel block in the same $t$-channel basis. By uniqueness of this expansion, the fusion kernel is real as well \cite{EberhardtCrossing}. Its continuation along conjugate parameter paths therefore obeys the Schwarz reflection relation
\beq
\overline{\mathbb F^{(c)}_{P_sP_t}[\mathbf P]}=\mathbb F^{(c^*)}_{P_s^*P_t^*}[\mathbf P^*],
\label{eq:fusion-schwarz}
\eeq
with each external momentum conjugated at the same puncture. Conjugating \eqref{eq:continued-fusion}, using \eqref{eq:block-schwarz} and \eqref{eq:fusion-schwarz}, therefore gives the fusion identity in the CRT-conjugate presentation $\mathcal C^\Theta$, with conjugated labels and coordinates, contour $\Gamma^*$ and conjugate residue contributions. Regrouping the lines and then applying CRT therefore agrees with applying CRT first and regrouping the CRT-transformed lines. Throughout, we use conjugate continuation paths in the two sectors and assume that the required transforms and their compositions exist on a common domain closed under these sewing and conjugation operations.

\paragraph{Exchanges, twists and handles.} We noted earlier that chiral blocks are in general multivalued functions of the puncture coordinates. To relate blocks with different puncture orderings by analytic continuation, we must therefore specify the exchange path. Clockwise and anticlockwise exchanges give the same final ordering, but their paths differ by a full winding, which can act on the block by nontrivial monodromy. In a channel where punctures $1$ and $2$ fuse to $p$, the local OPE power $(z_2-z_1)^{h_p-h_1-h_2}$ fixes the elementary braid factor in our normalization. The same factor thus applies to any block obtained by sewing to the $p$-leg of this three-point block.

Under chiral CRT the puncture coordinates follow the conjugate paths $z_i(t)\mapsto z_i(t)^*$. An anticlockwise exchange increases the argument of $z_2-z_1$ by $\pi$, so its conjugate decreases that argument by $\pi$ and gives a clockwise exchange. In a fixed chiral fusion channel $p$, choose the braid convention
\beq
\mathbb B_{12}^{p}=e^{\pi i(h_p-h_1-h_2)},
\qquad
\overline{\mathbb B_{12}^{p}}
=\bigl(\mathbb B_{2^*1^*}^{p^*}\bigr)^{-1}.
\label{eq:braid-schwarz}
\eeq
The inverse is thus taken at the conjugate weights \cite{EberhardtCrossing,PostTsiares}. The CRT-conjugate exchange is clockwise and starts with the punctures in the order $(1^*,2^*)$. It is therefore the inverse of the anticlockwise exchange that ends in this order, namely $\mathbb B_{2^*1^*}^{p^*}$.

For paired external labels and a fixed paired fusion channel $p$,\footnote{Here the intermediate weights are $(h_p,h_p^*)$, as they are for an intermediate observer in $\sigma_{\obs}$. Even with paired external labels, a change of channel re-expands a single paired block over two independent chiral labels. When both channels admit an expansion over  observers, the two sums must agree after the change of channel (Section~\ref{sec:bootstrap}).} the doubled exchange and its relation to the line twists are therefore
\beq
\mathsf B_{12}^{p}
\equiv\left|\mathbb B_{12}^{p}\right|^2
=e^{\pi(\kappa_p-\kappa_1-\kappa_2)},
\qquad
\mathsf B_{21}^{p}\mathsf B_{12}^{p}
=\frac{{\rm Tw}_p}{{\rm Tw}_1{\rm Tw}_2}.
\label{eq:paired-braid-balancing}
\eeq
Here $\mathsf B_{ab}$ denotes an elementary exchange in a fixed (say, anti-clockwise) sense, with the subscripts denoting the input ordering. Thus $\mathsf B_{21}$ has the same handedness as $\mathsf B_{12}$, whereas $(\mathsf B_{12})^{-1}$ reverses the exchange. Since the two exchanges have the same handedness, their composition is a double braid. The second identity expresses this double braid in terms of the line twists and is the ribbon balancing relation.

We have discussed the exchange in some detail because, when we glue a preparation containing $\mathsf B_{12}$ to its adjoint, we need to know which exchange appears on the other side of the gluing. Consider a network in a ball and choose a channel in which strands $1$ and $2$ fuse to $p$. We consider a configuration in which $p$ is nontrivial. Attach a thin spherical shell (a ``collar'') to the ball and extend the strands through it, with a single anticlockwise exchange $\mathsf B_{12}$ of strands $1$ and $2$. All other strands pass straight through. Chiral CRT reflects the exchange path, turning the half-turn clockwise. The network adjoint we will use in Section~\ref{sec:spherical-positivity} also exchanges the input and output cuts. Reading the reflected path from its end back to its start gives an anticlockwise exchange starting in the order $(2,1)$, so $\mathsf B_{12}^{\dagger}=\mathsf B_{21}$. Thus, when we glue this preparation to its adjoint to compute its squared norm in Section~\ref{sec:spherical-positivity}, the two collars together give the double braid $\mathsf B_{21}\mathsf B_{12}$ of \eqref{eq:paired-braid-balancing}. 

For the torus Dehn twist $\tau\mapsto\tau+1$, a chiral torus block is multiplied by $\mathbb T_P^{(c)}=e^{2\pi i(h(P)-c/24)}=\theta_{h(P)}/a(c)$, where the shift $-c/24$ is the cylinder vacuum energy.\footnote{In \cite{EberhardtCrossing}, the original block is expressed in terms of the Dehn-twisted block, so the corresponding coefficient is $(\mathbb T_P^{(c)})^{-1}=e^{-2\pi i(h(P)-c/24)}$.} Applying the chiral conjugation rules \eqref{eq:chiral-twist-schwarz} and \eqref{eq:bulk-framing-schwarz} to the two factors gives
\bea
\overline{\mathbb T^{(c)}_P}=e^{-2\pi i(h(P)^*-c^*/24)}=(\mathbb T^{(c^*)}_{P^*})^{-1}.
\eea
Here $\mathbb T_P^{(c)}$ acts on a chiral torus block. The doubled ribbon twist $\mathsf T$ of \eqref{eq:doubled-twist-operator} acts on an observer line $x$ by ${\rm Tw}_x=|\theta_{h_x}|^2$ and obeys $\mathsf T^\dagger=\mathsf T$. On the corresponding pair of torus characters, the doubled Dehn twist $\mathcal T$ also includes the cylinder shift, giving $|\mathbb T_{P_x}^{(c)}|^2={\rm Tw}_x/|a(c)|^2$.

To include handles we also need the $S$ move, which exchanges the two cycles of a once-punctured torus. Let $\mathcal H^{(c)}_P[P_k](\tau)$ be its one-point block, normalized as $q^{h(P)-c/24}(1+O(q))$, with core momentum $P$ and insertion weight $h_k=h(P_k)$. The transformation is \cite{EberhardtCrossing,PostTsiares}
\beq
\tau^{h_k}\mathcal H^{(c)}_P[P_k](\tau)=\int_{\Gamma_S}\!dP'\,\Sbb^{(c)}_{PP'}[P_k]\,\mathcal H^{(c)}_{P'}[P_k](-1/\tau)+\mathcal R^S_P(\tau).
\label{eq:torus-S-transform}
\eeq
The factor $\tau^{h_k}$ keeps track of the local coordinate at the puncture, and $\mathcal R^S$ includes the required residues. Representing the reflected torus by $\tau^\Theta=-\tau^*$ keeps it in the upper half-plane and sends $q$ to $q^*$. Conjugation then gives
\beq
\overline{\Sbb^{(c)}_{PP'}[P_k]}=e^{-\pi i h_k^*}\,\Sbb^{(c^*)}_{P^*P'^*}[P_k^*].
\label{eq:modular-S-schwarz}
\eeq
This is the inverse $S$ transform at the conjugate parameters. Although $S$ and $S^{-1}$ both send $\tau$ to $-1/\tau$, their actions on the local coordinate at the puncture differ by a half-turn. The insertion of weight $h_k$ detects this rotation, which accounts for the factor $e^{-\pi i h_k^*}$.\footnote{Choose $0<\arg\tau<\pi$. The block expansion and the conjugate logarithm give
\[
\overline{\mathcal H^{(c)}_P[P_k](\tau)}=\mathcal H^{(c^*)}_{P^*}[P_k^*](-\tau^*),\qquad \overline{\tau^{h_k}}=e^{-\pi i h_k^*}(-\tau^*)^{h_k^*}.
\]
Conjugating \eqref{eq:torus-S-transform} yields \eqref{eq:modular-S-schwarz}. Composing the $S$-kernel with itself gives $\bigl(\Sbb^{(c)}[P_k]\bigr)^2=e^{\pi i h_k}\mathbf1$ \cite{EberhardtCrossing}, with the prescribed contours and any required residue terms included in both applications. Hence $\bigl(\Sbb^{(c^*)}[P_k^*]\bigr)^{-1}=e^{-\pi i h_k^*}\Sbb^{(c^*)}[P_k^*]$, as required. The conjugation rule also agrees with the reality of $e^{-\pi i h_k/2}\Sbb^{(c)}[P_k]$ at real parameters \cite{EberhardtCrossing, PostTsiares}.} For the identity insertion ($k=\mathbf1$, $h_k=0$), the phase is one and the block is the character of the core. A generic core gives the cosine kernel \eqref{eq:char-S}. For an identity core the subtraction in \eqref{eq:vac-transform} gives the vacuum row \eqref{eq:rho0}. 

We write $\mathcal S_k$ for the modular move that exchanges meridian and longitude on a torus state with puncture label $k$. The gluing fixes whether we apply $S$ or $S^{-1}$ to the block at $c$. This choice of so-called ``lift" specifies how $\tau\mapsto-1/\tau$ acts on the local coordinate at the puncture. We apply the CRT conjugate of that move to the block at $c^*$. For the unpunctured torus we will write $\mathcal S=\mathcal S_{\mathbf1}$.

\paragraph{From the skeleton to observer amplitudes.} These elementary moves generate changes of block presentation on general sewing surfaces \cite{MooreSeiberg,EberhardtCrossing}. Writing $U_m^+(c)$ for a move from $\mathcal C$ to $\mathcal C'$, and $m^\Theta$ for the corresponding reflected move, their CRT compatibility is
\beq
\Theta_{\mathcal C'}^{\rm blk}\,U_m^+(c)
=U_{m^\Theta}^-(c^*)\,\Theta_{\mathcal C}^{\rm blk}.
\label{eq:crt-sewing-naturality}
\eeq
The transforms include their coordinate and framing factors. The relation is preserved by composition, while the continued Moore-Seiberg identities ensure agreement between sequences representing the same move with the same geometric data. Thus CRT gives a consistent conjugation of the sewing calculus on the domain.

We can now ask which microscopic observer data $\mathsf D$ satisfy crossing and give compatible amplitudes under admissible gluings. In Section~\ref{sec:positivity} we impose these gluing conditions together with positivity to constrain $\mathsf D$.

\section{Observer Bootstrap and Positivity}
\label{sec:positivity}

So far we have described the continued gluing calculus and its CRT structure. Now we describe the bootstrap/positivity constraints. We start by explaining the compact Chern-Simons description of RCFTs to illustrate how the universal chiral skeleton is distinct from  the microscopic theory.

\subsection{One Skeleton, Distinct Theories}
\label{sec:cs-rcft-parallel}

Compact Chern-Simons theory, for example $SU(2)_k$ at positive integer $k$, provides a model in which the basic observables are framed Wilson networks in $S^3$ or more general closed oriented three-manifolds \cite{WittenJones}. A network in a three-manifold with (punctured) boundary $\Sigma$ prepares a vector in $\mathcal H_{\rm CS}(\Sigma)$, the space of chiral conformal blocks of the corresponding rational chiral theory. The TQFT provides the spaces of junction intertwiners, their pairings and composition rules, and the fusion, braiding, twist and modular transformations. Once the line labels, junction tensors and all framings of a network are specified, its amplitude is fixed. Conformal blocks can therefore be associated to internal cuts of a closed geometry: this is (at least psychologically) in contrast with their usual role at the asymptotic boundary in AdS$_3$/CFT$_2$. We can think of closed Wilson networks in $S^3$ as a mental model for the amplitudes we will be considering after analytic continuation of the Virasoro sewing calculus. The continued Virasoro construction will, however, use different representation data and a different prescription for positivity, with the networks interpreted as observer amplitudes in dS$_3$.

In the ``TFT" construction \cite{FRS1}, the coefficients in conformal-block expansions of RCFT correlators can be computed as closed Wilson-network amplitudes. The coefficients $K^{(s)}_{p\bar p}$ in \eqref{s-channel-correlator} below provide examples: they are extracted by pairing the correlator state with the corresponding dual left and right $s$-channel block states, which closes the network. The networks thus encode the chosen RCFT's data, while the insertion-position and moduli dependence enters through the conformal blocks.

One observation (that does {\em not} generalize straightforwardly to the Virasoro case) is that there is an overall normalization that enters through the ambient TQFT. For a closed ribbon network $\Gamma$ in $S^3$, the TFT construction gives \cite{FRS1}
\beq
Z_{\rm TFT}(S^3,\Gamma)
=S_{00}\,\operatorname{Eval}_{\mathcal C}(\Gamma).
\label{eq:cs-network-normalization}
\eeq
Here $\operatorname{Eval}_{\mathcal C}(\Gamma)$ is computed from the network's line labels, junctions and sewing rules, with the empty network assigned the value one. The common factor $S_{00}=Z_{\rm TFT}(S^3)$ is given by the ambient skeleton, which in the compact case is CS TQFT. The full-theory data specify the ribbons and junctions entering the network evaluation. This separation into an empty-sphere factor and a normalized network evaluation will also be useful after continuation, but with some interesting nuances.

The full correlator is a tensor in the block space of the oriented double of the world sheet. For a closed oriented surface $\Sigma$, that double is $\Sigma\sqcup\overline\Sigma$, and the connecting three-manifold is topologically $\Sigma\times[0,1]$, decorated with the ribbons specifying the full theory \cite{FRS1,FRS5}. Thus a sphere or torus correlator has one chiral block factor for each orientation. Pairing this correlator state with dual block states on the two boundary components closes the connecting manifold, yielding its expansion coefficients as the closed Wilson-network amplitudes discussed above.

The chiral sewing theory alone does not fix the full RCFT data encoded in these networks. These data include the allowed pairs of left and right representations, their multiplicities, two-point pairings and OPE coefficients. We will denote them by $\mathsf D$. For example, $SU(2)_4$ has five chiral characters $\chi_\ell$, with $\ell=0,1,2,3,4$ corresponding to $SU(2)$ spin $j=\ell/2$. They admit two distinct torus partition functions \cite{CIZ}:
\beq
Z_{A_5}=\sum_{\ell=0}^{4}|\chi_\ell|^2,
\qquad
Z_{D_4}=|\chi_0+\chi_4|^2+2|\chi_2|^2.
\label{eq:cs-distinct-rcfts}
\eeq
Both theories can be described using the same $SU(2)_4$ blocks and sewing matrices, but they contain different left-right representation pairs and multiplicities.\footnote{The $D_4$ theory admits an extended chiral algebra through the conformal embedding $SU(2)_4\subset SU(3)_1$ \cite{BehrendPearcePetkovaZuber}. Its extended vacuum character is $\widehat\chi_0=\chi_0+\chi_4$: a single vacuum representation of the larger algebra decomposes into two representations of the original ambient chiral algebra.} The spectrum is only part of the full RCFT data: the OPE data must also give consistently factorizing correlators.

For four fixed external primary fields, the $s$ channel groups the insertions into pairs $(1,2)$ and $(3,4)$. The sphere correlator then has the conformal-block expansion
\bea
\mathcal G(z,\bar z)
=\sum_{p,\bar p}K^{(s)}_{p\bar p}[\mathsf D]\,
\mathcal F^{(s),{\rm L}}_p(z)\,
\overline{\mathcal F^{(s),{\rm R}}_{\bar p}(z)} , \label{s-channel-correlator}
\eea
where $z$ is the cross-ratio, and the coefficients
$K^{(s)}_{p\bar p}$ are built from the physical three-point couplings and two-point pairings in $\mathsf D$. The $t$-channel expansion is constructed in the same way, now grouping the fields into pairs $(2,3)$ and $(4,1)$. The chiral sewing skeleton fixes the change of block basis \cite{MooreSeiberg},
\bea
\mathcal F^{(s),{\rm L}}_p
=\sum_q F^{\rm L}_{pq}\mathcal F^{(t),{\rm L}}_q ,
\eea
and analogously for the right blocks, whose complex conjugates transform with $\overline{F^{\rm R}}$. Requiring the two channel expansions to give the same correlator leads to
\beq
K^{(t)}_{q\bar q}[\mathsf D]
=\sum_{p,\bar p}
F^{\rm L}_{pq}\,
\overline{F^{\rm R}_{\bar p\bar q}}\,
K^{(s)}_{p\bar p}[\mathsf D].
\label{eq:rcft-associativity}
\eeq
Re-expanding the $s$-channel correlator in the $t$-channel basis gives the right-hand side. The bootstrap requires these transformed coefficients to agree with those constructed directly in the $t$ channel from the \emph{same} spectrum, two-point pairings and three-point couplings. These are nonlinear constraints on $\mathsf D$.

We will view the Fuchs-Runkel-Schweigert (FRS) framework as a constructive solution to this RCFT sewing bootstrap \cite{FRS1,FRS5}, and emphasize the bootstrap rather than the solution methods. The motivation behind this slightly weaker perspective is that the bootstrap idea generalizes to settings beyond RCFTs, while the categorical methods used in the FRS construction do not straightforwardly generalize to irrational settings. FRS encodes the choice of the full RCFT in additional algebraic data for ribbon networks in the ambient chiral TQFT.\footnote{(This footnote can be omitted on first reading, without loss of continuity.) Categorically, the fixed chiral theory provides a modular tensor category $\mathcal C$, encoding its representations, fusion and braiding. The additional input for the FRS construction on oriented surfaces is a symmetric special Frobenius algebra $\mathsf A\in\mathcal C$. This gives an algebraic solution of the rational gluing bootstrap. We will use this separation between chiral kinematics and full-theory data, as well as some of the language, but (fortunately) will not need the heavy categorical machinery.} Here the full-theory data are constrained by consistency of the physical ribbon-network sewings in the ambient TQFT. This provides a solution of the bootstrap in which modular invariance and factorization of the resulting correlators are consequences.

The torus illustrates the same distinction without external insertions. Sewing the two-point pairing with its inverse traces over the full primary species. If $M_{i\bar\jmath}$ is their multiplicity in the left-right sector $(i,\bar\jmath)$, the result is
\beq
\mathcal C^{\rm RCFT}_{1,0}
=\sum_{i,\bar\jmath}M_{i\bar\jmath}\,
\chi_i\otimes\overline{\chi_{\bar\jmath}}.
\label{eq:rcft-full-torus}
\eeq
Explicit FRS solutions give partition functions like the one in \eqref{eq:cs-distinct-rcfts}. Since there is no natural conformal boundary for correlators to be defined, after continuation in the Virasoro theory, we will have to look for torus consistency elsewhere.

The unitary CS theory also provides a positive inner product on its cut spaces. Fix the data $\mathsf D$ and consider three-manifolds $M_i$ with a common boundary $\Sigma$. Each $M_i$ contains a Wilson network, with junction tensors and internal contractions specified using $\mathsf D$. Require the networks to meet $\Sigma$ at the same punctures, with matching line labels, orientations and framing data. The CS path integral on each such manifold prepares a state $\Psi_i[\mathsf D]\in\mathcal H_{\rm CS}(\Sigma)$. In a chosen block basis, this state is a linear combination of conformal blocks, with coefficients determined by the network. Gluing the $j$-th manifold to the oppositely oriented $i$-th manifold, with adjoint network insertions on the latter, computes their inner product:
\beq
G_{ij}
=\big\langle\Psi_i[\mathsf D],\Psi_j[\mathsf D]\big\rangle_{\rm CS},
\qquad
\sum_{i,j}\overline z_iG_{ij}z_j
=\left\|\sum_i z_i\Psi_i[\mathsf D]\right\|_{\rm CS}^{2}\geq0.
\label{eq:cs-inherited-positivity}
\eeq
Positivity here is inherited from the unitary CS inner product, with conjugate preparations, including their junction tensors and framing data, represented by the CS adjoint \cite{WittenBrasKets}. This guarantees nonnegative norms and positive semidefinite Gram matrices: general closed-network amplitudes need not be real or positive.

The CS inner product pairs chiral conformal blocks, while radial quantization pairs states of the full CFT on a circle, including all descendants. The full-theory data $\mathsf D$ connect these descriptions: the two-point pairings and OPE couplings must be compatible with the CS adjoint, so that reflected and conjugated field insertions are represented by adjoint networks. The conformal blocks lead to the coordinate dependence, including the coordinate transformations under reflection, while the unitary chiral representations provide the positive descendant pairings. With these identifications, reflected CFT correlators have the usual interpretation as norms and overlaps of radial states.

The RCFT example motivates formulating physical positivity through a suitable adjoint gluing. We define a suitable network adjoint and the relevant notion of positivity in Section~\ref{sec:spherical-positivity}. But first we describe the sewing bootstrap.

\subsection{Wilson Network Bootstrap}
\label{sec:bootstrap}

In a given RCFT, four field insertions on the sphere specify a correlator. In the de Sitter problem, a sphere with four labelled punctures can occur as a cut through an observer network in $S^3$. Inside one ball, the network can do many things and need not be unique. The network in the ball prepares a state on the sphere, and gluing in a complementary ball gives the amplitude of the closed network.

Let $N$ denote a closed observer process. We specify which observers take part, which lines meet at each junction, and how the lines run through the three-manifold, including any knotting or linking. We also fix the line and bulk framings. A separating cut $\Sigma$ gives the two pieces oppositely oriented boundaries, with labels $x$ and $x^\vee$ at corresponding punctures\footnote{We also allow $\Sigma$ to consist of several disjoint cut surfaces, in which case we glue along each in turn.}. On each side of $\Sigma$ we expand the state in tensor products of Virasoro blocks, one at $c$ and one at $c^*$. To glue the pieces, we pair the block at $c$ in one piece with a dual block at $c$ in the other, and likewise at $c^*$. We use the continued Virasoro TQFT block pairing \mbox{\cite{CEZ1}} whenever it is defined on the preparations being glued\footnote{Any remaining pairing data are part of the bootstrap, as in Section~\ref{sec:reality}.}. For a connected cut of genus $g$ with $n$ punctures, we write $\beta^{\rm blk}_{g,n}$ for the product of these two bilinear block pairings. At each puncture labelled $x$, gluing also includes the scalar factor $B_x^{-1}$. We write $\beta^{\mathsf D}_{g,n}$ for the full pairing including these scalar factors, with the puncture labels understood. If the two pieces prepare $X$ and $Y$, their gluing gives $\mathcal A_{\mathsf D}^{\Sigma}(N)=\beta^{\mathsf D}_{g,n}(X,Y)$. For any two admissible cuts, or collections of cuts, of the same $N$, we require
\beq
\mathcal A_{\mathsf D}^{\Sigma}(N)=\mathcal A_{\mathsf D}^{\Sigma'}(N)
\equiv \operatorname{Eval}_{\mathsf D}(N).
\label{eq:observer-cut-independence}
\eeq
Each candidate theory specifies a class $\mathfrak C$ of observer processes and preparations, closed under the cuts, gluings and adjoints it admits. For example, the pairing $B_x$ lets us glue matching ends of an existing line, while creating an $x,x^\vee$ pair from empty observer input (a cup) requires a physical preparation of its own. If the admitted junctions and sewings contain that cup, it belongs to $\mathfrak C$ and is subject to spherical positivity (discussed in the next subsection). One thing to sharpen in future work is to define $\mathfrak C$ more explicitly \cite{GMM}.

On a fixed cut, a \emph{presentation} is a choice of block basis \cite{CK}. Changing the basis on one side and making the dual change on the other preserves the contraction for any $\mathsf D$. A bootstrap constraint arises when the microscopic data give us an independent construction of the quantity being re-expanded. On the four-punctured sphere, for instance, the fusion kernel gives the $t$-channel coefficients of any proposed $s$-channel sum. The bootstrap asks whether we get those coefficients when we sew directly in the $t$ channel, using the same microscopic data. 

We now impose four-point crossing and compatibility with torus sewings, as the two key bootstrap conditions.

\paragraph{Four observers on a sphere.}
Fix four external observer labels in cyclic order $1,2,3,4$. Consider an interaction in the ball for which the external legs are specified and the exchanged observer is summed over. In the $s$ channel we join the $1,2$ junction to the $3,4$ junction. In the $t$ channel we apply the same rule to the pairs $(2,3)$ and $(4,1)$. A ball containing a junction gives its three-point coupling $C$. For each exchanged observer, the joined junctions give the corresponding four-point block pair (an entity that has existence in the skeleton), with the inverse two-point coefficient $B^{-1}$ multiplying the two junction couplings. A sum over exchanged observers denotes the full spectral decomposition for that pair and includes integration over any continuous part with the sewing measure of the candidate theory. Thus in the two channels we obtain
\beq
\begin{aligned}
\mathcal C_{0,4}^{(s)}
 &=\sum_{x\in\sigma_{\obs}}K_s(x)\,
      \mathcal F_x^{(s)}\otimes\overline{\mathcal F_x^{(s)}},
 & K_s(x)&=C_{12;x}\, B_x^{-1}\, C_{x^\vee;34},\\
\mathcal C_{0,4}^{(t)}
 &=\sum_{y\in\sigma_{\obs}}K_t(y)\,
      \mathcal F_y^{(t)}\otimes\overline{\mathcal F_y^{(t)}},
 & K_t(y)&=C_{23;y}\, B_y^{-1}\, C_{y^\vee;41}.
\end{aligned}
\label{eq:sphere-full-sewing}
\eeq
The semicolon marks the leg being glued. The cyclic order and framing of the external lines are held fixed.

We impose associativity of the observer interaction by requiring these two preparations to agree as possibly distributional states on the four-punctured sphere. If $\widehat K_s$ and $\widehat K_t$ denote the coefficient distributions in \eqref{eq:sphere-full-sewing}, the equation in the $t$ basis is
\beq
\widehat K_t=(U_F\otimes\overline{U_F})\,\widehat K_s .
\label{eq:four-puncture-full-bootstrap}
\eeq
For instance, the continuum part on the right has coefficient $\sum_x K_s(x)\,\mathbb F^{(c)}_{P_xQ}\,\overline{\mathbb F^{(c)}_{P_xQ'}}$ at two independent momenta $Q,Q'$. The full transform includes the residues of \eqref{eq:continued-fusion} in each factor. It must reproduce the $t$-channel coefficient distribution on paired observer labels, constructed directly from the same microscopic data. This constrains both the spectrum and the couplings. Pairing either state with a fixed preparation in the complementary ball using $\beta^{\mathsf D}_{0,4}$ therefore gives the same amplitude. 

\paragraph{Torus gluing and vacuum closing.} On top of 4-point sphere crossing, we require spherical and torus evaluations of the same framed network in $S^3$ to agree whenever both decompositions are admitted. This is motivated by the roles of sphere crossing and one-point torus modular covariance in the sewing consistency of 2d CFT. Here the genus-one requirement constrains a common vacuum closing together with the observer data, with the one-point modular kernel entering through punctured-torus gluings. We expect these requirements to control higher-genus gluings as well, but will not try to prove it.

The configuration of two linked observer loops joined by a ribbon $k$, discussed in Section~2.5 of \cite{CEZ2}, illustrates how the one-point modular kernel enters this requirement. Start with a solid-torus neighbourhood of one loop, whose boundary is punctured by $k$. In the complementary solid torus, leave a thin empty tube parallel to its core and disjoint from the network. The intervening region is a decorated torus collar containing the second loop and the remaining part of the joining ribbon. Sewing on this collar leaves an unpunctured torus preparation, which is then closed by the empty complementary solid torus. We describe this final closing by a linear functional $\Lambda_{\emptyset}$ on the span of admitted unpunctured torus preparations. Whenever these sewings are admitted, the result must agree with the spherical evaluation of the same framed network, using the same microscopic observer data. Since the once-punctured-torus decomposition of this configuration involves $\mathcal S_k$, the one-point modular kernel is implicitly present.

Let us consider a network built from observer lines and junctions in the interior of a solid torus. It prepares a state $\Phi$ on the unpunctured boundary. In the gluing to $S^3$, the continued modular move $\mathcal S$ exchanges meridian and longitude and expresses $\Phi$ in the cycles of the empty complementary torus. What value does the empty filling assign to this expansion? As in Section~\ref{sec:reality}, we write $\Lambda_{\emptyset}(\Phi)$ for the full operation, including the cycle exchange. We seek one linear functional $\Lambda_{\emptyset}$ on the span of the states these networks prepare. Whenever the same framed network can also be glued from balls, the closing must reproduce that spherical evaluation. In particular, any linear relation among torus preparations must hold among the corresponding spherical amplitudes. The functional can have finite values on this span even when the vacuum-character state associated with the empty solid torus is non-normalizable in the ambient Virasoro TQFT \cite{CEZ1,CEM}.

Consider a single unknotted loop $\gamma_x$ carrying the observer label $x$. We will assume for the present discussion that the theory admits the arc $X_x$ as a preparation of finite gluing norm\footnote{Note that it is possible that the arc does not exist in the microscopic theory. In holographic theories, this may be more natural \cite{GMM}. In such theories, the arc may still exist in the effective theory (more related discussions, later), but no representative unknot provides the microscopic spherical norm to fix the closing on $\Psi_x$.}. For a core line $x$, gluing its two ends gives $B_xB_x^{-1}=1$, and hence the torus preparation $\Psi_x=\chi_x\otimes\overline{\chi_x}$. A sphere $\Gamma$ meeting $\gamma_x$ at two points cuts the loop into an arc $X_x$ and its adjoint $X_x^\dagger=\Theta(rX_x)$ in the complementary ball (see Section~\ref{sec:spherical-positivity}). In the reference bulk framing and the Seifert zero framing of the loop, the two gluings must give
\beq
\Lambda_{\emptyset}(\Psi_x)
=\beta^{\mathsf D}_{0,2}(X_x,X_x^\dagger)
=G^{\mathsf D}_\Gamma(X_x,X_x).
\label{eq:observer-tube-sewing}
\eeq
When spherical gluing fixes the arc norm on the right, it fixes the closing on $\Psi_x$.  If the finite pairing at a sharp observer label is itself unknown, \eqref{eq:observer-tube-sewing} relates two quantities to be determined together. For a distributionally normalized arc we compare the two cuts on the same admitted wave packet, whenever the gluing is finite. 

Loosely, torus gluing consistency plays the role of modular consistency in a 2D CFT, testing the observer data against the modular gluing rules. The empty closing can be defined on admitted torus preparations even when it is not represented by a normalizable torus state and no finite-norm microscopic cup preparation is admitted. Spherical gluings of admitted junction preparations and more general networks can still constrain it.  

 The action of Dehn twists is useful for understanding an important feature of closing. The meridian of the empty complementary torus bounds a disk in the filling. A Dehn twist about this meridian therefore extends over the solid torus. Gluing after this twist should therefore give the same framed network once we compensate for the change in bulk framing \cite{WittenJones}. In the cycles of the observer torus this requires
\beq
\Lambda_{\emptyset}\!\left(\mathcal S^{-1}\widehat{\mathcal T}\mathcal S\,\Phi\right)
=\Lambda_{\emptyset}(\Phi),
\qquad
\widehat{\mathcal T}={\cal A}_{\rm fr}\,\mathcal T ,
\label{eq:empty-filling-disk-twist}
\eeq
for every (admitted) preparation $\Phi$, with the boundary cycles transformed accordingly. To understand the twist action, note that sewing together the ends of a cylinder with the chosen internal Virasoro module, gives the character of that module. Thus, in the complementary channel, $\mathcal S\Phi$ is a superposition of left-right character pairs, whose coefficients can depend on both module labels. Including the framing factor of \eqref{eq:doubled-framing-anomaly}, $\widehat{\mathcal T}$ multiplies each pair of weights $(h,\bar h)$ by $e^{2\pi i(h-\bar h)}$. For a core $x$, these are the weights appearing in the expansion of $\mathcal S\Psi_x$.

This twist action allows us to understand the importance of the domain of the closing functional. On the standard real contours, with independent momenta $P,\bar P\geq0$, the compensated twist multiplier is
\[
t(P,\bar P)
=e^{2\pi i(h(P)-\bar h(\bar P))}
=e^{-\pi\lambda/6}e^{2\pi i(P^2-\bar P^2)}.
\]
Since $\lambda>0$, $1-t$ is nowhere zero on these contours. Writing $L$ for the closing in the complementary channel, if $L(tf)=L(f)$ held for all smooth compactly supported coefficient functions, then $L(f)=0$ identically. Thus allowing ordinary distributions on this full test space does not lead to a nonzero closing. Our condition applies only to admitted preparations expressed in the complementary channel. Dividing their coefficient functions by $1-t$ need not give another admitted preparation, so the preceding argument does not apply on this domain. The effective cap of Section~\ref{sec:observer-residue-closure} illustrates this distinction by evaluating analytically continued densities away from the real momentum contours.

Formally gluing two empty balls gives the amplitude $Z\equiv Z_{\mathsf D}(S^3)$ of the empty $S^3$. The torus expression is $Z=\Lambda_{\emptyset}(\Psi_{\mathbf1})$, with $\Psi_{\mathbf1}$ denoting the empty solid torus even when $\mathbf1\notin\sigma_{\obs}$. For $Z\ne0$ we write
\beq
\operatorname{Eval}_{\mathsf D}(N)=Z\,\mathcal E_{\mathsf D}(N),
\qquad
\mathcal E_{\mathsf D}(\varnothing)=1.
\label{eq:observer-network-normalization}
\eeq
This equation is reminiscent of \mbox{\eqref{eq:cs-network-normalization}}, but it is important to note that this is {\em not} a demand on the ambient continued ``TQFT". The observer bootstrap instead constrains the normalized evaluations $\mathcal E_{\mathsf D}(N)$ in the microscopic theory. Indeed, if one views individual RCFTs as being bootstrapped from the CS TQFT skeleton, without postulating the ambient TQFT normalization in \eqref{eq:cs-network-normalization} for RCFT amplitudes, the overall normalization remains unfixed \cite{FFRSUniqueness,RunkelBoundaryA}. 

We will think of $Z_{\mathsf D}(S^3)$ as a ``formal" un-normalized microscopic empty-sphere amplitude. Taking $Z_{\mathsf D}(S^3)$ to be non-zero, this common factor cancels from the normalized sewing equations and the relational probabilities. The microscopic bootstrap (in the case we have checked \cite{GMM}) determines normalized amplitudes, with an overall scale left free. The effective vacuum cap we will discuss in the next section provides a candidate semiclassical weight for holographic theories. But we will see that this is more naturally thought of as an approximate count of macroscopically indistinguishable states, rather than as the normalization of the empty-ball preparation. Furthermore, an overall $\beta$-independent rescaling of this effective weight changes the cap entropy by an $\mathcal{O}(1)$ constant, which is subleading to both the leading and logarithmic terms.

In real-$c$ Virasoro TQFT the identity character associated with the empty solid torus is non-normalizable, so ordinary Hilbert-space gluing leaves the empty-$S^3$ amplitude undefined \cite{CEZ1}. The same difficulty motivates a conjectural prescription for this amplitude in complex Virasoro TQFT \cite{CEM}. Equation~\eqref{eq:observer-tube-sewing} suggests how an observer theory can accommodate this non-normalizability. Even if no normalizable torus state represents the empty filling, as a linear functional, its action on an admitted tube preparation can be finite\footnote{The continued generalized minimal models provide examples in which one can find strong evidence that the microscopic vacuum closing is well defined and consistent on the admitted torus preparations, and yet no normalizable torus state represents it \cite{GMM}.}. If the theory also admits the arc $X_x$ as a microscopic preparation, sewing it to its adjoint must reproduce the torus closing $\Lambda_{\emptyset}(\Psi_x)$. 

We will discuss microscopic examples in \cite{GMM}. We turn next to the adjoint that enters \eqref{eq:observer-tube-sewing}.

\subsection{Positivity on Spherical Cuts}
\label{sec:spherical-positivity}
\label{sec:relational-probabilities}

When the spherical arc preparation is admitted, we saw that \eqref{eq:observer-tube-sewing} gives its squared norm\footnote{In this subsection and the next, for concreteness, we will often assume that cup preparations have finite gluing pairings. But the discussion of adjoint and positivity is more general.}. Now we want to answer the more general question: what goes in the other ball as the adjoint, when the preparation is more general? This question will lead us to a notion of dS positivity, and a natural quantum interpretation involving observer preparations and their coherent superpositions. 

Choose a sphere $\Gamma\simeq S^2$ separating $S^3=B_-^3\cup_\Gamma B_+^3$. An admitted observer network inside $B_+^3$, assembled from the spectrum and interactions in $\mathsf D$, defines a state preparation $X$ on $\Gamma$. Preparations $X_i$ with the same boundary data may have different networks and interactions in their interiors, and we allow their finite coherent superpositions $\sum_i z_iX_i$. The fixed boundary data include the punctures, line labels and orientations, local coordinates at the punctures, and ribbon framings. On a four-punctured sphere, for example, the cross-ratio is a common argument of all the blocks in the superposition. Continuously labelled preparations may be smeared in the labels for which the gluing is distributional. 

To compute an overlap, we need a conjugate preparation that can be placed in $B_-^3$ and glued to a preparation in $B_+^3$. For $n$ punctures we use the gluing pairing $\beta^{\mathsf D}_{0,n}$ of Section~\ref{sec:bootstrap}. This means that a block at $c$ is paired with its dual at $c$, and likewise at $c^*$. This gluing is bilinear. The complex conjugation in an overlap enters when we construct the preparation in $B_-^3$. Our construction here has similarities to \cite{WittenDeSitter}, which combined a bilinear gravitational path-integral pairing of asymptotic past and future states with an antilinear CPT map to define a Hermitian pairing. 

To motivate things, we proceed as follows. Surround the ball preparing $v$ by a spherical shell $S^2\times[0,1]$. In the shell we can put any admitted framed observer network whose ends on the inner sphere match those of the ball. For example, suppose four lines enter the shell. Two join at a trivalent junction and continue as one line, while the other two pass straight through. The outer sphere then has three punctures. Gluing the shell to the ball prepares a state $Av$ on this sphere, where $A$ denotes the operation defined by the network in the shell.

We can also glue the shell to the complementary ball first. Let $u$ be the state that this ball prepares on the oppositely oriented outer sphere, with dual labels at the punctures. The union now prepares a state $r(A)u$ on the inner sphere, with orientation opposite to that induced by the original ball. To construct $r(A)u$, we follow the network from the outer sphere toward the inner sphere. In this direction the single outer leg of the junction splits into its two inner legs. In the first order of gluing we pair $Av$ with $u$ on the three-punctured sphere. In the second, we pair $v$ with $r(A)u$ on the four-punctured sphere. Both give the amplitude of the same closed framed network.

For an admitted region with input cut of type $(g,n)$ and output cut of type $(g',n')$, the same argument gives
\beq
\beta^{\mathsf D}_{g',n'}(Av,u)
=\beta^{\mathsf D}_{g,n}\bigl(v,r(A)u\bigr).
\eeq
What this means is that $r(A)$ is simply the transpose of $A$ with respect to the bilinear gluing pairings.\footnote{To make this intuitive, assume that the pairing is finite dimensional, and choose a basis $e_i$ on a cut $\Sigma$ of type $(g,n)$ and a basis $\check e_j$ on the oppositely oriented cut with dual puncture labels. The matrix $(P_\Sigma)_{ij}=\beta^{\mathsf D}_{g,n}(e_i,\check e_j)$ then includes the scalar factors $B_x^{-1}$. In the shell example, $P_{\rm in}$ represents $\beta^{\mathsf D}_{0,4}$ and $P_{\rm out}$ represents $\beta^{\mathsf D}_{0,3}$. With states written as columns, the gluing identity takes the form $P_{\rm in}\,r(A)=A^{\mathrm t}P_{\rm out}$. For nondegenerate pairings this gives $r(A)=P_{\rm in}^{-1}A^{\mathrm t}P_{\rm out}$. Choosing dual bases at each cut makes $(P_\Sigma)_{ij}=\delta_{ij}$ and hence $r(A)=A^{\mathrm t}$.} In particular, $r(aA)=a\,r(A)$ for $a\in\mathbb C$. The same reversal applies to a ball preparation: its sole outgoing boundary becomes an incoming boundary. Explicitly, for a compatible state $u$ on the oppositely oriented cut,
\bea
(rX)(u)=\beta^{\mathsf D}_{0,n}(X,u)
      =X^{\mathrm t}P_\Gamma u,
\eea
where the last expression uses the matrix notation of the preceding footnote. This is the preceding transpose identity with $A=X$, viewing the ball preparation as a map from scalars to boundary states, and taking $v=1$. Thus $rX=X^{\mathrm t}P_\Gamma$ is a linear functional, with no complex conjugation.

To obtain the adjoint preparation, we apply CRT to the reversed network, as in Section~\ref{sec:conjugations}. CRT conjugates coefficients and exchanges the chiral sectors. Let $X^\dagger$ denote the boundary state prepared by the resulting network in the complementary ball $B_-^3$. This ball also defines a linear functional: it takes a preparation $Y$ in the original ball and returns the amplitude obtained by gluing. Explicitly,
\[
\beta^{\mathsf D}_{0,n}(Y,X^\dagger)
=[\Theta(rX)](Y)
=\overline{(rX)(\Theta Y)}.
\]
The last equality specifies how CRT acts on the functional $rX$: apply CRT to its argument and conjugate the resulting amplitude. The left-hand side expresses the same operation as gluing to the complementary-ball state $X^\dagger$. Using this correspondence between a state and its gluing functional, we write the antilinear network adjoint as\footnote{We are being slightly pedantic about distinguishing the state from the functional, but this is really familiar from kets and bras: $
|X\rangle\longmapsto\langle X|=\Theta(rX),
\ 
\langle X|Y\rangle=\beta^{\mathsf D}_{0,n}(Y,X^\dagger)$. 
Here $X^\dagger$ is the complementary-ball state that implements the bra through gluing. The extra discussion maybe warranted because we start with bilinear gluing, {\em before} establishing a Hilbert-space inner product.}
\bea
X^\dagger=\Theta(rX).
\eea
Each reversed line carries the label $x^\vee$. By Section~\ref{sec:reality}, its conformal weights coincide with those of $x$ and are unchanged under CRT. We require this adjoint to square to the identity, reverse composition and respect the admitted gluings on $\mathfrak C$. 

Taking the adjoint in different block presentations of the same preparation must give the same conjugate state. Since $X^\dagger=\Theta(rX)$, we must check this compatibility for both the bilinear reversal $r$ and CRT. For $r$, the relevant check is that changing the block presentation does not change the bilinear contraction. On the four-punctured sphere, the bilinear gluing pairing can be evaluated by re-expanding the blocks on either side of the cut in the channel used on the other side. The fusion-kernel identity ensures that these two calculations agree, including the pairing factors, see eqs.~(3.15)-(3.16) of \cite{CEZ2}. On the once-punctured torus, the corresponding identity is the symmetry of the $S$-kernel under exchange of the two core labels, with the gluing weights included, see eq.~(2.66) of \cite{EberhardtCrossing}. We can use these identities with the continued contours and residues of Section~\ref{sec:crt-sewing}, including the puncture-coordinate factor in \eqref{eq:torus-S-transform}. For CRT, the compatibility with changes of presentation is expressed by \eqref{eq:crt-sewing-naturality}. These identities provide the checks for the (continued) Virasoro block pairings. Any physical pairing not part of the continued skeleton, such as the norm of an admitted arc preparation, must satisfy the same compatibility with changes of block presentation.

In the fixed scalar conventions of Section~\ref{sec:reality}, the coupling assigned to the adjoint vertex satisfies
\[
C_{z^\vee y^\vee x^\vee}=\overline{C_{xyz}},
\]
with the vertex marking transported by the adjoint and no additional braid or twist. An individual oriented coupling can be complex.  If a microscopic identity junction with $C_{\mathbf1;x}=B_x$, and erasure of its identity leg are both admitted, the resulting $x,x^\vee$ arc is a cup preparation. Its physical gluing must satisfy the same finiteness and positivity requirements as other admitted preparations.

In constructing the conjugate preparation, we transport all boundary data, including the ribbon framings. We use the adjoint rules from Section \ref{sec:crt-sewing},
\[
\mathsf T_x^\dagger=\mathsf T_x,
\qquad
\mathsf B_{xy}^\dagger=\mathsf B_{yx}.
\]
Here $\mathsf B_{xy}$ denotes a crossing of observer lines $x$ and $y$. Taking the network adjoint reverses the inputs and outputs but preserves the handedness of the crossing, so $\mathsf B_{xy}^\dagger\mathsf B_{xy} =\mathsf B_{yx}\mathsf B_{xy}$ is a double braid and does not generally reduce to the identity. Note that this double braid distinguishes the adjoint gluing $X^\dagger\cup_\Gamma X$ from an ordinary mirror double. As discussed in Section~\ref{sec:spin-framing}, a full twist in a fixed observer sector $x$ multiplies a preparation by the positive real number ${\rm Tw}_x=e^{2\pi\kappa_x}$. The conjugate preparation therefore carries the same multiplier. Gluing the twisted preparation to its adjoint multiplies its self-overlap by $({\rm Tw}_x)^2$, leaving its sign unchanged. 

Remarkably, the braid and twist relations we have arrived at by ``physical" arguments here, are those of the Type~II ribbon adjoint in \cite{StirlingWu}. For the compact real form of $U_q(\mathfrak{sl}_2)$ at $q>0$, the braiding on representations obeys the same adjoint rule, see Sec.~2.6 of \cite{NeshveyevTuset}. In forming the adjoint gluing, we join matching ribbon ends with their specified framings, without introducing any additional twist.

We can now glue $Y$ in the original ball to $X^\dagger$ in the complementary ball.\footnote{In the notation of Section~\ref{sec:crt-sewing}, consider a term $\alpha(A\otimes\overline B)$ in $X$. After reversing the sewing that provides this term, we can call $A^r$ for the factor at $c$ and $\overline{B^r}$ for the factor at $c^*$. Writing the $c$ factor first on both sides of the cut, the two steps in forming $X^\dagger$ give $\alpha(A\otimes\overline B)
\xrightarrow{\ r\ }
\alpha(A^r\otimes\overline{B^r})
\xrightarrow{\ \Theta\ }
\overline{\alpha}(B^r\otimes\overline{A^r}).
$
Thus the $c$ factor of $X^\dagger$ comes from the $c^*$ factor of $X$. When we glue to a term $U\otimes\overline V$ in $Y$, the bilinear block pairing $\beta^{\rm blk}_{0,n}$ pairs $U$ with $B^r$ at $c$ and $\overline V$ with $\overline{A^r}$ at $c^*$. The full pairing $\beta^{\mathsf D}_{0,n}$ also includes the puncture factors $B_x^{-1}$.} Their overlap is
\beq
\langle X,Y\rangle_{\mathsf D,\Gamma}
=\beta^{\mathsf D}_{0,n}(Y,X^\dagger)
=\operatorname{Eval}_{\mathsf D}
\bigl(X^\dagger\cup_\Gamma Y\bigr)\equiv G^{\mathsf D}_\Gamma(X,Y).
\label{eq:physical-preparation-pairing}
\eeq
Bilinearity of $\beta^{\mathsf D}_{0,n}$ and antilinearity of the adjoint make this expression antilinear in $X$ and linear in $Y$. Thus $G^{\mathsf D}_\Gamma$ is determined by the physical bilinear pairing and the network adjoint.\footnote{We expect that the basic pairings are in effect bootstrapped along with the microscopic closing.} As in Section~\ref{sec:cs-rcft-parallel}, we impose adjoint compatibility on the full evaluation, including any filling used to close the network. Thus we require $\operatorname{Eval}_{\mathsf D}(N^\dagger) =\overline{\operatorname{Eval}_{\mathsf D}(N)}$ for a closed network $N$. Applying this to the glued preparation exchanges its two halves, so $G^{\mathsf D}_\Gamma(Y,X) =\overline{G^{\mathsf D}_\Gamma(X,Y)}$. Cut independence, \eqref{eq:observer-cut-independence}, allows us to compute this overlap on any admitted cut of the closed framed network.

The substantial demand is that for any finite collection of preparations $X_i$ with the same boundary data, we require the Gram matrix to be positive semidefinite,
\beq
G^{\mathsf D}_{\Gamma,ij}
\equiv G^{\mathsf D}_\Gamma(X_i,X_j),
\qquad \bigl(G^{\mathsf D}_{\Gamma,ij}\bigr)_{i,j}\succeq0.
\label{eq:spherical-reflection-positivity}
\eeq
This is a statement about preparations within the theory, not about the ambient block pairing (which is indefinite). Equivalently, the norm of every coherent superposition must satisfy
\beq
\left\langle\sum_i z_iX_i,\sum_j z_jX_j\right\rangle_{\mathsf D,\Gamma}
=\sum_{i,j}\overline z_iG^{\mathsf D}_{\Gamma,ij}z_j\geq0.
\label{eq:spherical-positivity-inequality}
\eeq
This requirement applies to every admitted spherical cut and every choice of its boundary data. The diagonal entries are the individual squared norms, while the off-diagonal entries determine interference between preparations. For example, positivity for two preparations implies
\beq
\bigl|G^{\mathsf D}_\Gamma(X,Y)\bigr|^2
\leq G^{\mathsf D}_\Gamma(X,X)\,G^{\mathsf D}_\Gamma(Y,Y).
\label{eq:observer-overlap-bound}
\eeq
While Hermiticity follows from the adjoint compatibility imposed on $\mathsf D$, positivity is a bootstrap requirement. One can investigate the positivity properties of various simple networks, and learn various simple lessons about the nature of these theories. But we will leave a systematic exploration for upcoming work \cite{GMM}. 

In unitary Chern-Simons theory, the ambient cut space already provides positivity, as in \eqref{eq:cs-inherited-positivity}. The infinite-dimensional quantum-group description of Virasoro fusion \cite{PonsotTeschner} suggests investigating an analogous realization after continuation. Our continuation takes $q$ to positive real values, for which the compact real form of $U_q(\mathfrak{sl}_2)$ has the ribbon-adjoint relations used here \cite{NeshveyevTuset,StirlingWu}. This motivates asking whether a quantum-group realization of the continued skeleton can make our pairing manifestly positive on the span of admitted observer preparations. We leave this possibility, and its compatibility with the holographic requirements discussed below, for the future.  

\paragraph{Positivity and general cuts.} Each entry of the spherical Gram matrix is the amplitude of a particular closed framed network, $X_i^\dagger\cup_\Gamma X_j$. If we evaluate that network on a higher-genus cut, \eqref{eq:observer-cut-independence} requires us to recover the same answer. Thus a spherical positivity inequality can also constrain amplitudes computed by torus gluing. For example, whenever the spherical arc preparation of the observer unknot is admitted, \eqref{eq:observer-tube-sewing} gives $\Lambda_{\emptyset}(\Psi_x)\geq0$ (at the reference framings). Note that closing includes the exchange of torus cycles and is distinct from adjoint gluing along the torus itself.\footnote{A possible extension would be to require that the amplitudes obtained by adjoint gluing of observer preparations with a common marked boundary $\Sigma_g$ form a positive semidefinite Gram matrix also for $g>0$. We do find evidence for this in continued generalized minimal models \cite{GMM}, but we will not undertake a systematic exploration of it here. At genus one, gluing a solid torus to its adjoint with meridian matched to meridian gives $S^2\times S^1$.}

\subsubsection{Holographic CRTs}\label{sec:holographic-preparations}

We will refer to microscopic theories that satisfy the bootstrap and positivity conditions we have described here, as Conformal Relational Theories (CRT). We will postpone a more detailed discussion for future work \cite{GMM}, and limit ourselves to some brief comments here.

We will present evidence for the existence of an explicit class of non-trivial interacting CRTs that satisfy these conditions (including the braiding and twist conjugation rules), in \cite{GMM}. These examples have a discrete observer spectrum and arise from analytically continued generalized minimal models (GMM) \cite{ZamolodchikovGMM}. In CFT literature, GMMs are known to solve the 4-point sphere bootstrap, but they are viewed as non-unitary. This is based on the standard radial-quantization adjoint. We have checked that they satisfy positivity under our de Sitter-inspired adjoint (and also that they satisfy bootstrap conditions including a consistent closing), in many non-trivial configurations. The positivity tests in \cite{GMM} also imply the naturalness of the line $\Re\ c=13$. 

We emphasize however that these are still not {\em holographic} CRTs, just as minimal models are not holographic CFTs. GMMs have a degenerate observer spectrum that includes a microscopic identity. A holographic theory would also have to account for the semiclassical entropy, as discussed in Section~\ref{sec:results}. We view GMM theories as the simplest examples for ``categorical" solutions to the continued bootstrap, analogous in spirit to those provided by the FRS construction for the ordinary RCFT bootstrap. We present some speculative comments about holographic CRTs in the rest of this section.

In a holographic CRT, we envisage empty (semi-classical) de Sitter space as a macroscopic specification compatible with many microscopic states. A semi-classical conical defect is a further restriction on that ensemble, reducing the entropy\footnote{GMM-CRTs contain the identity as an explicit microscopic label.  It seems that the two classes of theories lie on two sides of the label plane with the identity lying on the boundary \cite{GMM}. So we will generally not view GMM as a candidate holographic CRT in this paper.}. The identity label could appear as an effective label without occurring among the microscopic observers. Note that associativity can still compare the two ways of joining three observer lines, without an identity \cite{LodayVallette}. The pentagon compares sequences of such moves for four lines. Both relations may make sense without a tensor unit among the observer labels, as in a semigroup category \cite{StroinskiSemigroup}. 

An arc that creates an observer pair could likewise exist only as an effective object. If the identity junction and erasure of its identity leg are admitted, the resulting arc is a cup preparation. If the identity (and its removal) is allowed only in the effective description, the resulting pair-creation operation is likewise effective. In a fusion category, rigidity provides a cup $\mathbf{1}\to x\otimes x^\vee$ for every line $x$ \cite{EGNO}. The quantum Lorentz group \(D(U_q(\mathfrak{su}_2))\) at positive real \(q\) illustrates that an invariant pairing does not require the existence of a normalizable pair-creation state. Its infinite-dimensional principal-series representations admit an invariant bilinear pairing for sewing, even though there is no normalizable invariant vector that creates the corresponding pair from the vacuum \cite{FairbairnMeusburger}. 

Ordinary Virasoro TQFT provides a related motivation: although a two-point Virasoro block exists for matching representations, the standard TQFT construction does not furnish a well-defined gluing inner product on the twice-punctured sphere \cite{CEZ1}. The existence of the bilinear block used to join lines therefore does not itself guarantee a finite-norm cup preparation. This does not mean that bootstrap cannot sometimes provide such a cup (this is what happens in continued generalized minimal models \cite{GMM}), but it does raise the possibility that it may not need to.

We will therefore entertain the absence of finite microscopic cups and standalone unknots as a natural possibility, motivated by the limitations of ordinary Virasoro-TQFT gluing and by noncompact representation-theoretic examples. Effective observer loops need not share this microscopic obstruction. In Section \ref{sec:results}, we will argue that even in theories where the microscopic identity and the cup operation may not be available, effective notions of ``vacuum" and defects as {\em macroscopic} states can be, and that they can reproduce semi-classical gravitational thermodynamics.

\subsection{Relational Quantum Mechanics of Observers}\label{relational}

We can now discuss the physical state space. By \eqref{eq:observer-overlap-bound}, a zero-norm superposition has zero overlap with every preparation. We identify preparations whose difference has zero norm. After this identification, every nonzero superposition has strictly positive squared norm. Completing this space in the resulting norm --so that every Cauchy sequence of states has a limit -- is a standard construction, and gives the physical Hilbert space. This quotient and completion are analogous to the Osterwalder-Schrader Hilbert-space reconstruction in reflection positivity \cite{OsterwalderSchrader}, even though our construction is not a standard Euclidean QFT set up. Gluing operations compatible with the network adjoint respect this identification. Indeed, for a zero-norm superposition $n$,
\[
\|An\|^2=\langle n,A^\dagger A n\rangle=0,
\]
provided the composed preparation $A^\dagger A n$ is admitted, since $n$ has zero overlap with every preparation. Thus preparations representing the same physical state remain equivalent after applying $A$, so the operation is well defined on the quotient state space.

The state space and gluing operations above provide the ingredients for a quantum description of measurements. Before analytic continuation, bootstrap describes AdS/CFT pairs, where the observer and measuring apparatus  can be external to the system\footnote{In other words, the full CFT can be treated as an ``observed'' system. In the bulk language, AdS quantum gravity is in a box. Of course, one could also have observers within AdS/CFT, but the crucial point is that in AdS/CFT there are simple (boundary-)local ways of coupling the entire system to external observers.}. After the analytic continuation to de Sitter on the other hand, the observer, apparatus and the degrees of freedom that register the result are all included in the quantum process described by the network. Following usual terminology, we will use the word \emph{record} to describe the physical state of an observer or apparatus that registers an outcome, such as a detector click or a pointer position. We will briefly outline how probabilities relating such records can emerge. The discussion here feels like merely scratching the surface, so we will leave detailed explorations for later work. Relational perspectives on quantum mechanics has often been emphasized, see e.g., \cite{RovelliRelational}.

Specifying a measurement requires choosing the apparatus preparation, as well as its interactions and the outgoing states that represent its possible records. Let the input ball prepare the state $X$ on its boundary $\Gamma_{\rm in}$. As in some of the discussions in Section~\ref{sec:spherical-positivity}, we can place the network describing the apparatus interaction in a spherical shell around the ball, with junction coefficients specified by $\mathsf D$. Gluing the inner boundary of the shell to $\Gamma_{\rm in}$ defines a linear map $A$. The enlarged ball then prepares $AX$ on the outer boundary of the shell, $\Gamma_{\rm out}$. We take the subspaces carrying distinct apparatus records to be mutually orthogonal in the physical inner product on $\Gamma_{\rm out}$. 

For a measurement realized within the admitted gluing calculus, projecting the output onto the subspace carrying the records $(a,b)$ defines the map $M_{a,b}=P_{a,b}A$, where $P_{a,b}$ is the corresponding orthogonal projector.\footnote{The pair $(a,b)$ specifies a joint record. For fixed $a$, alternative detector results such as ``click'' and ``no click'' correspond to different values of $b$.} Let $\psi$ denote the physical state represented by the input preparation $X$, including the initial state of the observer and apparatus. Then $M_{a,b}\psi$ is the unnormalized output preparation corresponding to the records $(a,b)$, including the remaining degrees of freedom of the measured system and apparatus. Its squared norm gives the weight assigned to those records. Choosing the network and identifying its records is part of specifying which measurement is performed, as in ordinary quantum mechanics. 

For example, consider the $s$- and $t$-channel sums (in 4-point crossing): they prepare the same state. Simply expressing the state in a chosen channel is not a measurement of the exchanged label. A measurement would require an admitted interaction with an apparatus that makes the apparatus record the label, or the range of labels, that was detected, with distinct outcomes represented by mutually orthogonal record subspaces. Once we choose mutually orthogonal subspaces to represent the records (including all limits in the physical norm), the Hilbert space on the output sphere provides the corresponding orthogonal projectors. To realize this measurement in a given observer theory, we must be able to construct the interaction $A$ and the maps $P_{a,b}A$ selecting its records from the admitted gluings. In that sense, our observer theory's fundamental challenge is the same as for any microscopic theory: how do robust classical records in a specific basis emerge from the microscopic dynamics? 

For output preparations on spherical cuts, gluing to their conjugates gives the nonnegative squared norms required by Section~\ref{sec:spherical-positivity}:
\[
\|M_{a,b}\psi\|^2
{}=\operatorname{Eval}_{\mathsf D}\!
 \bigl((M_{a,b}X)^\dagger\cup_{\Gamma_{\rm out}}M_{a,b}X\bigr)
=\langle\psi,M_{a,b}^\dagger M_{a,b}\psi\rangle
\geq0.
\]
Cutting at the output sphere gives the squared norm on the left. If we cut instead at the boundary of the ball containing $X^\dagger$, the other ball prepares $M_{a,b}^\dagger M_{a,b}X$. This gives the inner product on the input sphere. If the input is a coherent superposition, either cut also gives the same interference terms in the weight of the chosen apparatus record. The positive operators encoding the outcomes are therefore $E_{a,b}=M_{a,b}^\dagger M_{a,b}$ on the admitted preparations for which this composition is defined. Their positivity follows from the physical pairing we have already constructed, while their particular form depends on the chosen measurement.

For a fixed measurement, let $b$ range over exhaustive, mutually exclusive recorded alternatives at fixed $a$, and define $E_a=\sum_b E_{a,b}$ in the sense of quadratic forms. Orthogonality of the record subspaces makes their squared-norm weights additive. For example, $a$ could specify an observer's clock reading and $b$ the detector result registered at that reading \cite{PageWootters}. Using the usual Born-rule interpretation of squared norms, the conditional probability is
\beq
p(b\mid a;\psi)
=\frac{\|M_{a,b}\psi\|^2}
{\sum_{b'}\|M_{a,b'}\psi\|^2}
=\frac{\langle\psi,E_{a,b}\psi\rangle}
{\langle\psi,E_a\psi\rangle},
\qquad
0<\langle\psi,E_a\psi\rangle<\infty.
\label{eq:relational-probabilities}
\eeq
Whenever the indicated expectations and sum are defined, these probabilities are nonnegative and sum to one. By \eqref{eq:observer-cut-independence}, each weight is independent of the cut used to evaluate its closed framed network, so all admissible gluings give the same conditional probability. Positivity gives us the state-space structure, the measurement specification identifies the records, and the Born rule leads to the probability interpretation. The probabilities relate physical records within the observer process and require no preferred global time. The general idea of associating states to (Cauchy) hypersurfaces \cite{Wall} and amplitudes to spacetime regions is of course familiar from a path integral perspective. See also related discussions in \cite{OecklGeneralBoundary}. Note however that our system is not a local quantum field theory and the cuts are not Cauchy slices: these are admitted cuts in the bootstrapped theory. Note also that our discussion in this paper is entirely the analogue of Euclidean physics, while allowing cuttings and gluings. Understanding the emergence of consistent Lorentzian evolution is clearly an extremely important (and potentially tractable) problem for the framework. We believe this will require a relational understanding of observer braiding and twisting, but we will not undertake it here.

In the fixed (reference) framing of \eqref{eq:observer-network-normalization}, the common factor $Z_{\mathsf D}(S^3)$ in the closed amplitudes cancels between the numerator and denominator of \eqref{eq:relational-probabilities} as long as this factor is nonzero. 

Gluing consistency and spherical positivity therefore constrain the observer theory, in the spirit of crossing and reflection positivity in a unitary CFT. Here the quantum states are constructed from observer preparations. For a microscopic observer with a finite-norm arc, \eqref{eq:observer-tube-sewing} gives the squared norm of the arc $X_x$. When the empty ball itself is admitted as a microscopic preparation $X_\emptyset$, spherical positivity requires
\beq
Z_{\mathsf D}(S^3)
=G^{\mathsf D}_\Gamma(X_{\emptyset},X_\emptyset)\geq0.
\label{eq:empty-ball-physical-norm}
\eeq
When $0<Z_{\mathsf D}(S^3)<\infty$, the empty-ball preparation can be normalized to a unit vector on the unpunctured sphere. In Section~\ref{sec:results} we obtain the semiclassical vacuum and defect entropies from the logarithm of an effective cap weight at fixed macroscopic observer data.

\section{The Observer Unknot and the Horizon}
\label{sec:results}

To connect these fairly abstract discussions with de Sitter gravity, let us now consider a ball containing a defect worldline. Its boundary is a sphere with a marked point at each end of the worldline. Divide the sphere into two disks, one containing each point. Viewed as a statement about the cut-open state, we can ask a natural question about (entanglement) entropy: what entropy do we associate to one disk when the opening angle of the defect is held fixed? In fact the same dividing circle is present in empty de Sitter space as well, so the question can also be asked without any punctures. Comparing the empty and defect geometries then measures the change in disk entropy upon inserting the defect. 

The crucial point is that we can formulate these questions directly in our setting, without relying on the bulk de Sitter EFT. In the holographic CRT that we outlined earlier, we expect that the arc in the ball can describe a preparation at macroscopic resolution even if the microscopic CRT has no cup that creates the pair. The natural way to define this disk entropy is by sewing replicas of this effective preparation. We will see that this becomes possible, because the analytic continuation of the Virasoro sewing data suggests a cap that can be used to compute the amplitude for (effective) closed observer tubes. The goal of this section is to develop this and to connect the results with expectations from semi-classical dS gravity and thermodynamics. Earlier solid-torus constructions in de Sitter gravity include \cite{BanadosBrotzOrtiz,GovindarajanKaulSuneeta}.

\subsection{Two Gluings of the Observer Unknot}
\label{sec:observer-torus-cap}

To connect the disk entropy question to a calculation using torus characters, we need two descriptions of the same closed amplitude. The spherical cut identifies the preparation whose disk replicas we will consider, while the torus cut provides a way to evaluate its closing. We first explain this identification when the spherical preparation exists microscopically, and then turn to the effective description needed for the de Sitter calculation.

Let $\gamma_x$ be an unknotted observer loop in $S^3$. Its tubular neighbourhood $T_{\obs}$ and its complement $T_{\rm comp}$ are solid tori. The meridian of either is the longitude of the other, so
\beq
S^3=T_{\obs}\mathop{\cup}_{S}T_{\rm comp}.
\label{eq:observer-heegaard-splitting}
\eeq
We use the reference bulk and line framings of Section~\ref{sec:spin-framing}. The modular $S$-move puts the observer tube in the cycle basis appropriate to the empty complementary torus.

A sphere $\Gamma$ meeting $\gamma_x$ twice gives an alternate cut of the same geometry. Each ball contains an arc. Suppose first that a microscopic CRT admits this cut, and that the arc $X_x$ has finite gluing norm. The complementary ball contains $X_x^\dagger$, and cut independence and spherical positivity require
\beq
\Omega_x^{\mathsf D}
\equiv\Lambda_{\emptyset}(\Psi_x)
=G^{\mathsf D}_{\Gamma}(X_x,X_x)\geq 0,
\qquad
\Psi_x=\chi_x\otimes\overline{\chi_x}.
\label{eq:unknot-two-gluings}
\eeq
Thus the torus closing computes the same amplitude as gluing the spherical preparation to its adjoint. We write $x=\mathbf1$ for the empty tube, whether or not $\mathbf1\in\sigma_{\obs}$.

Compact Chern-Simons theory illustrates the relation between the cuts. A solid torus with a simple core $i$ prepares $|i\rangle$, and the empty torus prepares $|0\rangle$. The $S$-gluing gives $S_{0i}$. Gluing the two balls along the spherical cut joins their arcs into an unknot, giving the quantum dimension $\dim_q i$ relative to the empty configuration: $S_{0i}=S_{00}\dim_q i$, with $S_{00}=Z(S^3)$ \cite{WittenJones,WongShrinkability}.

For the de Sitter calculation we specify the character pair carried by a {\em macroscopic} observer tube and denote the response of the effective cap by $\Omega_x^{\rm eff}$. We will compute this from the modular transform of the character, together with a prescription for the empty complementary filling. Distinct microscopic preparations may reproduce this effective character pair at macroscopic resolution. For the empty geometry, a possible spectral characterization is that their complementary-channel coefficient profiles should approximate $\rho_0(P)\overline{\rho_0(P')}$, the modular profile of the effective vacuum character pair. We expect that the effective cap can be well-defined even when the {\em microscopic} cup is not part of the admitted preparations. In that case, the cap weight need not be the squared norm of a microscopic arc state. The next subsection uses the spherical description to formulate the disk replicas and states the additional assumption under which $\log\Omega_x^{\rm eff}$ gives the disk entropy in the effective description.

\subsection{Replicas and an Entropy Interpretation of the Effective Cap}
\label{sec:plane}
\label{sec:vacuum-cap-approximation}

We will write $\Gamma=A\cup_C B$, where $A$ and $B$ are disks with common boundary $C$. In the presence of the arc, $A$ contains the puncture $x$ and $B$ the puncture $x^\vee$. To motivate our replica sewing, it is useful to keep in mind a pure entangled state in the familiar case where the Hilbert space factorizes as $\mathcal H_A\otimes\mathcal H_B$. 

Cutting the macroscopic observer geometry along $\Gamma$ gives two
balls, each containing an arc of the observer loop. These play the
roles of ket and bra in the effective sewing, even when the microscopic CRT has no cup that prepares the pair $x,x^\vee$. Gluing the balls back together along $B$ joins the arcs at the puncture in $B$ and leaves two copies of $A$ exposed, one from each ball. In the factorized example these two faces carry the ket and bra indices of the unnormalized reduced density matrix $K_A$. Gluing them together gives $\Tr K_A$ and restores $S^3$ with its closed loop. Now, take two copies of the geometry obtained after gluing along $B$, each with a ket and a bra face on $A$. Joining the ket face of each copy to the bra face of the other contracts the two copies of $K_A$ cyclically, giving $\Tr K_A^2$. The ratio of this, to that of closing the two copies separately is
\beq
\frac{\Tr K_A^2}{(\Tr K_A)^2}=\Tr\rho_A^2,
\qquad \rho_A=\frac{K_A}{\Tr K_A}.
\label{eq:disk-replica-purity}
\eeq
Its negative logarithm is the second R\'enyi entropy of $A$: a pure state of the sphere can have a mixed restriction to a disk, even with a fixed $x$. We will use the above sewing construction to {\em define} the disk entropy in our effective description. To give this quantity a complete microscopic definition, one would have to identify which observables belong to $A$, including at its boundary $C$. 

The same construction extends to the higher R\'enyi entropies. Take $n$ copies of the cut geometry, using the same observer tube label $x$ on every copy. Join the faces on $B$ within each copy and the faces on $A$ cyclically between copies. In the factorized example this computes $\Tr K_A^n$: we denote the corresponding unnormalized amplitude in our effective description by $Z_n^{\rm eff}[x]$.  For $n=1$ this closes the tube once, so $Z_1^{\rm eff}[x]=\Omega_x^{\rm eff}$.  

To evaluate $Z_n^{\rm eff}[x]$, we first identify the geometry and observer configuration produced by the cyclic gluing. For positive integer $n$, the cyclic gluing produces the $n$-fold cover of $S^3$ branched along $C$ \cite{HikidaNishiokaTakayanagiTaki}. We may take $C$ to be the core of $T_{\rm comp}$, an unknot linked once with the observer core. The branched cover is again $S^3$. On $T_{\obs}=D^2\times S^1$ it runs $n$ times around the $S^1$ direction, so the observer lifts to one connected core. For the empty geometry we keep $C$ and leave this core unoccupied. 

The connected replica geometry is thus again $S^3$ with a single observer core. For the vacuum and defect preparations considered here, we assume that the effective replica amplitude depends only on the resulting framed manifold and observer insertion, with no additional contribution associated with the replica locus $C$. We retain the original tube label $x$ and use the reference framing. We will refer to this assumption as our ``smooth horizon" approximation in the effective limit. With this assumption, the connected replica geometry has the same weight $\Omega_x^{\rm eff}$ as a single copy. In the denominator, each of the $n$ copies closes in its own $S^3$, giving $(\Omega_x^{\rm eff})^n$. For $\Omega_x^{\rm eff}>0$ and integer $n>1$ the cap prescription therefore gives
\beq
Z_n^{\rm eff}[x]=\Omega_x^{\rm eff},\qquad
S_{n,{\rm cap}}[x]\equiv\frac{1}{1-n}
     \log\frac{Z_n^{\rm eff}[x]}{(Z_1^{\rm eff}[x])^n}
   =\log\Omega_x^{\rm eff}.
\label{eq:observer-replica-cap}
\eeq
Continuing this constant contribution to $n=1$ gives $\log\Omega_x^{\rm eff}$ for the cap term in the von Neumann entropy. An analogous disk sewing in analytically continued Chern-Simons theory gives the topological entropy $\log|S_{0j}|^2$ at fixed Wilson-line label $j$ \cite{HikidaNishiokaTakayanagiTaki}.

The empty geometry has the same disk cut even though it has no punctures. The change in its cap entropy upon insertion of (say) the defect observer is
\beq
S_{n,{\rm cap}}[x]-S_{n,{\rm cap}}[\mathbf1]
 =\log\frac{\Omega_x^{\rm eff}}{\Omega_{\mathbf1}^{\rm eff}} .
\label{eq:ambient-normalized-loop}
\eeq
Any common normalization of the cap cancels in this difference. So would a seam factor (possibly depending on $n$ and $\beta$) that was the same for every $x$. The vacuum entropy itself, $\log\Omega_{\mathbf1}^{\rm eff}$, depends on the normalization of the effective cap and on our assumption that the replica locus carries no additional weight. If $\Omega_x^{\rm eff}<\Omega_{\mathbf1}^{\rm eff}$, inserting the defect lowers the disk entropy obtained from the cap relative to empty de Sitter space. We will find precisely this decrease, later.

For a microscopic calculation/interpretation of this entanglement, one would need to identify (a) the pure preparation corresponding to the macroscopic state prepared by the ball, (b) the observables assigned to $A$ (including at its boundary $C$), and (c) the partial trace implemented by sewing along $B$. One could then test \eqref{eq:ambient-normalized-loop} against the corresponding change of disk entropy. 

Notably, the replica pattern suggests a possible state-counting interpretation for the effective cap. A maximally mixed density matrix on $N$ states,
$\rho_N=\mathbf1_N/N$, satisfies
\[
\Tr\rho_N^n=N^{1-n},\qquad S_n(\rho_N)=\log N.
\]
The normalized replica amplitude in \eqref{eq:observer-replica-cap} has precisely this dependence on $n$, with $N$ replaced by $\Omega_x^{\rm eff}$. Under the smooth-horizon hypothesis, the effective disk entropy therefore behaves as though it arose from an equally weighted set of states. This suggests interpreting $\Omega_x^{\rm eff}$ as an effective multiplicity whenever the smooth-horizon approximation applies.

We can now ask what this effective multiplicity counts. A natural guess is that it counts microscopic states on the sphere compatible with the specified macroscopic geometry. The tube label $x$ specifies the insertion in the replica calculation. Let $[x]$ denote the geometric data that a microscopic state must reproduce to realize that insertion at the macroscopic resolution\footnote{One should compare this to specifying the mass of the BTZ black hole at a macroscopic resolution, so that we still have an ensemble of states to carry the BTZ entropy.}. For a conical defect, for example, we specify the opening angle to a prescribed accuracy. Distinct microscopic states may agree on these geometric data. When the data can be measured on $A$, it constrains the reduced state on the disk while leaving its response to finer measurements undetermined. If the macroscopic data $[x]$ select a finite-dimensional subspace $\mathcal H_{\mathsf D,[x]}$ of microscopic states on the sphere
$\Gamma$, its multiplicity can be counted as
\beq
\mathcal N_{\mathsf D}[x]\equiv
\Tr_{\mathcal H_{\mathsf D,[x]}}\mathbf1 .
\label{eq:macroscopic-band-trace}
\eeq
A simple illustration of how the effective vacuum could arise is provided by a tensor factorized microscopic band
\[
\mathcal H_{\mathsf D,[\mathbf1]}=\operatorname{span}\{|i\rangle_A\otimes|i\rangle_B:\ i=1,\ldots,N\},
\]
where the states in each disk form an orthonormal set and the band is a proxy for the same empty geometry at macroscopic resolution. Suppose the sphere preparation is
\[
|\Psi_{\mathbf1}\rangle=\frac{1}{\sqrt N}\sum_{i=1}^{N}|i\rangle_A\otimes|i\rangle_B.
\]
For (effectively) ``pair-created" states, this is a plausible structure. Tracing over $B$ gives
\[
\rho_A=\frac{1}{N}\sum_{i=1}^{N}|i\rangle_A\langle i|,\qquad S_n(\rho_A)=\log N=\log\dim\mathcal H_{\mathsf D,[\mathbf1]}.
\]
Thus the disk entropy counts the compatible microscopic sphere states in this example. These states may carry microscopic punctures unresolved by the effective geometry. A useful precedent is provided by fixed-area states in gravity, whose R\'enyi entropies are independent of $n$ at leading semiclassical order \cite{DongHarlowMarolf}. At fixed de Sitter radius, fixing the macroscopic opening angle also fixes the leading horizon circumference, suggesting a similar interpretation here.

From this viewpoint, specifying a conical defect should restrict the microscopic ensemble and reduce its multiplicity. The calculation in Section~\ref{sec:vacuum-sphere-weight} is consistent with this expectation: the same effective closing gives a smaller amplitude when a conical defect is specified.  This fits the statistical interpretation of empty de Sitter space as a state of maximum entropy, with localized excitations restricting the compatible microscopic states \cite{CLPW}. Note however, that identifying the effective multiplicity suggested by the replica calculation, with the number of microscopic sphere states is a further conjectural (but we believe, plausible) step.

Interestingly, the torus and sphere descriptions suggest a common origin for the spectral and counting interpretations. Specifying the effective character pair of a macroscopic vacuum or defect fixes its coefficient profile in the complementary torus channel through the modular $S$-transform. Distinct microscopic preparations compatible with the same macroscopic data should reproduce this profile approximately (i.e., in a coarse-grained sense). Applying the effective vacuum cap (see next subsection) for the empty complementary filling gives $\Omega_x^{\rm eff}$. The effective vacuum cap can be viewed as the torus implementation of the smooth horizon approximation. On the spherical cut, the smooth-horizon replica sewing gives the normalized amplitudes $(\Omega_x^{\rm eff})^{1-n}$, see \eqref{eq:observer-replica-cap}. Thus the weight computed from the modular coefficient profile has the replica dependence of an equally weighted set of states.

We therefore conjecture that whenever this effective smooth-horizon description applies,
\beq
\mathcal N_{\mathsf D}[x]\simeq\Omega_x^{\rm eff},
\label{eq:effective-multiplicity-matching}
\eeq
for the vacuum as well as for defects. Here $\simeq$ denotes agreement within the accuracy of the effective description at the specified macroscopic resolution. With the cap normalization fixed, the entropy predicted by the replica prescription is $\log\Omega_x^{\rm eff}$. The conjecture is loosely analogous to Cardy's relation between dual-channel vacuum data and averaged microscopic state counts: here, the connection is supplied by the torus closing and spherical replica descriptions of the same effective preparation. Note also that neither the modular re-expansion nor the smooth-horizon replica relation {\em directly} requires $\lambda\to\infty$, so the proposed matching may hold already at finite $\lambda$. We can think of this as an analogue of the fact that Cardy formula holds even at finite-$c$ (as an asymptotic high energy statement). Of course, the large-$\lambda$ limit is where we expect comparison with semiclassical gravitational thermodynamics to make sense.

\subsection{Cap Closure in the Weight Variable}
\label{sec:observer-residue-closure}

After the modular $S$-move the character of the specified tube provides a spectral density $S_x(P)\,dP$, the coefficient of $\chi_P$ in the complementary channel at central charge $c$. We seek a functional on this density to describe the empty complementary solid torus. Appendix~\ref{app:three-point-cap} motivates such a functional by continuing the identity-insertion limit of the Liouville three-point coefficient $C_0$ (which is a theory-independent structural piece in our gluing calculus). This use of the identity in the sewing skeleton is available even when the microscopic spectrum has no identity observer. We use the same functional for the empty tube and for a tube carrying a defect.

The natural spectral variables of the observer bootstrap are the conformal weights $(h_x,h_x^*)$, or equivalently the charges $(\Delta_x,\kappa_x)$ of \eqref{eq:pair-channel-charges}. In particular, $h_x=(\Delta_x-i\kappa_x)/2$ is linear in these charges, while $P_x$ is a non-linear parametrization of the same representation. 
This motivates our choice to evaluate a density in $h$ for the effective closing. Let $\omega=f(P)\,dP$ be a spectral density. With $h=Q^2/4+P^2$, the change of variable gives 
\[
\omega(P)=f(P)\,dP=\widetilde f(h)\,dh,
\qquad
\widetilde f(h)=f(P(h))\,\frac{dP}{dh}
=\frac{f(P(h))}{2P(h)}.
\]
This is the Jacobian of the weight-variable prescription of \cite{CEM}. To evaluate $\widetilde f$ at $h_\star$, choose a nonzero root $P_\star$ of $h(P)=h_\star$. For $f$ regular near $P_\star$ we can express the evaluation as a residue,
\beq
\mathcal C_{h_{\star}}[\omega]
=\frac{1}{2\pi i}\oint_{\gamma_{\star}}
\frac{\omega(P)}{h(P)-h_{\star}}
=\frac{f(P_{\star})}{2P_{\star}},
\label{eq:observer-weight-residue}
\eeq
where $\gamma_\star$ is a small positively oriented contour around $P_\star$ that excludes $-P_\star$. The residue at the pole of $1/(h(P)-h_\star)$ evaluates $\widetilde f(h_{\star})$, so the factor $1/(2P_{\star})$ is the same Jacobian written in contour form.

The vacuum character $\chi_{\mathbf1}=\chi^{\rm Verma}_{h=0}-\chi^{\rm Verma}_{h=1}$ subtracts the module generated by the level-one null state. This suggests taking the corresponding difference of evaluations of the analytically continued weight density,
\beq
\mathcal C_{\mathbf1}=\mathcal C_{h=0}-\mathcal C_{h=1},
\qquad
P_0=\frac{i}{2}(b+b^{-1}),\qquad
P_1=\frac{i}{2}(b^{-1}-b).
\label{eq:observer-vacuum-residue}
\eeq
At real $0<b<1$, the interval $0\leq h\leq 1$ lies strictly below the branch point $h=Q^2/4$. To evaluate the same density at both ends of this interval, we follow the vacuum branch $P(h)=i\sqrt{Q^2/4-h}$ continuously from $h=0$ to $h=1$, which gives the two roots displayed above. We then continue both roots in $b$ to the de Sitter ray, and CRT gives us the conjugate roots $P_0^*,P_1^*$ in the minus sector.\footnote{Our common branch gives $P_1=-P_0'$, where $P_0'$ is the momentum used for the $h=1$ character in \eqref{eq:vac-transform}. Either root gives the same character because it is even in $P$. Directly reusing the momentum representative in \eqref{eq:vac-transform} would suggest $P_1=P_0'$. With $P_0$ kept fixed, however, this would evaluate the two residues on different sheets of $P(h)$, reversing the sign of the Jacobian $1/(2P)$ in the $h=1$ term. This would change their relative sign, multiplying the empty-sphere weight (see later) by $\beta^2$ on the de Sitter ray and changing the coefficient of $\log S_{\dS}$ from $-3$ to $-5$.}

The effective vacuum dual also passes the disk-twist check of Section~\ref{sec:bootstrap}. Since $e^{2\pi i h}=1$ at both $h=0$ and $h=1$, we have $\mathcal C_{\mathbf1}[e^{2\pi i h}\omega] =\mathcal C_{\mathbf1}[\omega]$. Together with the conjugate relation, this implies that the CRT-paired effective closing after the $S$-move satisfies the framing-corrected disk-twist relation~\eqref{eq:empty-filling-disk-twist}.

Let $S_x(P)$ denote the modular row of the observer character. For a nondegenerate label, $S_x(P)=\Sbb_{P_xP}=2\sqrt2\cos(4\pi P_xP)$, as in \eqref{eq:char-S}. For the empty tube, $S_{\mathbf1}(P)=\rho_0(P)$ includes the vacuum null subtraction. The residue expression and its paired response are
\beq
\begin{aligned}
a_x^{\rm res}
&=\mathcal C_{\mathbf1}[S_x(P)\,dP]
=\frac{S_x(P_0)}{2P_0}-\frac{S_x(P_1)}{2P_1},\\
\Omega_x^{\rm eff}\equiv\Omega_x^{\rm res}&=|a_x^{\rm res}|^2.
\end{aligned}
\label{eq:observer-residue-response}
\eeq
The observer dependence enters through $S_x$, while $\mathcal C_{\mathbf1}$ implements our effective vacuum dual.

The vacuum subtraction is made within each auxiliary chiral expression before pairing the two sectors. The two terms therefore interfere in the final absolute square. For the empty tube, $S_{\mathbf1}=\rho_0$, and the effective empty-sphere response is
\beq
\Omega_{S^3}^{\rm eff}\equiv\Omega_{S^3}^{\rm res}
=\left|\mathcal C_{\mathbf1}[\rho_0(P)\,dP]\right|^2\geq0.
\label{eq:positive-vacuum-residue-effect}
\eeq
Here $\Omega_{S^3}^{\rm eff}=\Omega_{\mathbf1}^{\rm eff}$. The subtraction in $\rho_0$ belongs to the character of the empty tube, and the one in $\mathcal C_{\mathbf1}$ to the complementary filling.

\subsection{The Sphere Amplitude and Thermodynamics}
\label{sec:vacuum-sphere-weight}

We first evaluate the empty-sphere weight at fixed $\beta$. Its dependence on $\beta$ can be compared directly with the vacuum-kernel calculation of Collier, Eberhardt and M\"uhlmann \cite{CEM}. CRT pairs our chiral residue with its conjugate, resulting in a manifestly non-negative quantity. This was previously noted in \cite{CK}.

Set $\omega_0(P)=\rho_0(P)\,dP$. The effective empty closing gives
\beq
a_{\mathbf1}^{\rm res}
=\mathcal C_{\mathbf1}[\omega_0]
=\frac{\rho_0(P_0)}{2P_0}
 -\frac{\rho_0(P_1)}{2P_1}.
\label{eq:vacuum-sphere-chiral-residue}
\eeq
The row $\rho_0$ already includes the null subtraction for the empty-tube character. The difference in \eqref{eq:vacuum-sphere-chiral-residue} leads to the corresponding subtraction for the empty complementary filling. With the branches fixed in \eqref{eq:observer-vacuum-residue}, direct evaluation gives
\beq
\begin{aligned}
\rho_0(P_0)&=-4\sqrt2\,
 \sin(\pi b^2)\sin(\pi b^{-2}),\\
\rho_0(P_1)&=-\rho_0(P_0),\\
a_{\mathbf1}^{\rm res}
&=\frac{8\sqrt2\,ib}{1-b^4}\,
 \sin(\pi b^2)\sin(\pi b^{-2}).
\end{aligned}
\label{eq:vacuum-sphere-chiral-explicit}
\eeq

On the dS slice \eqref{eq:ds-beta-parametrization}, CRT pairs this auxiliary chiral expression with its complex conjugate. Using $b^2=-i\beta$, we obtain
\beq
\Omega_{S^3}^{\rm eff}
\equiv |a_{\mathbf1}^{\rm res}|^2
=\frac{128\,\beta}{(1+\beta^2)^2}\,
\sinh^2(\pi\beta)\sinh^2(\pi/\beta).
\label{eq:positive-sphere-weight}
\eeq
For comparison, denote the chiral quantity in eqn. (5.6) of \cite{CEM} by $S_{\mathbf1\mathbf1}^{\rm CEM}$. Their continued sphere expression is $Z_{\rm CEM}(S^3)=(S_{\mathbf1\mathbf1}^{\rm CEM})^2$. On the same $|b|<1$ branch,
\[
a_{\mathbf1}^{\rm res}=2\sqrt2\,S_{\mathbf1\mathbf1}^{\rm CEM},
\qquad
\Omega_{S^3}^{\rm eff}=8\,|Z_{\rm CEM}(S^3)|.
\]
Thus the full $\beta$ dependence agrees with their result in absolute value. The factor of eight reflects the chiral-kernel normalization. The authors of \cite{CEM} adjust the chiral prefactor to match the gravity one-loop result. We use the character-kernel normalization of \eqref{eq:rho0}. 

For the empty geometry at fixed $\beta$, the replica formula \eqref{eq:observer-replica-cap} gives
\beq
S_{n,\rm cap}[\mathbf1]=\log\Omega_{S^3}^{\rm eff}
=\log\!\left[\frac{128\,\beta}{(1+\beta^2)^2}
\sinh^2(\pi\beta)\sinh^2(\pi/\beta)\right].
\eeq
The normalization of the effective filling fixes an additive constant in this absolute entropy. Absolute-square sphere amplitudes also appear in the analytically continued Chern-Simons construction of \cite{HikidaNishiokaTakayanagiTaki}. Note that this can be viewed as an ``improvement" on the Euclidean gravitational path integral, whose phase depends on the contour for the conformal factor. For the effect of including an observer in gravity, see \cite{MaldacenaObservers}. Our calculation uses the framing conventions of Section~\ref{sec:spin-framing}. Conjugate pairing retains the real framing factors in \eqref{eq:continued-framing-twist} and \eqref{eq:doubled-framing-anomaly}.

The semiclassical limit is $\beta\to0$. Expanding \eqref{eq:positive-sphere-weight} gives
\beq
\Omega_{S^3}^{\rm eff}
=32\pi^2\beta^3e^{2\pi/\beta}
\left[1+O(\beta^2)+O(e^{-2\pi/\beta})\right].
\label{eq:sphere-weight-small-beta}
\eeq
Using $S_{\dS}=2\pi(\beta^{-1}-\beta)$ from \eqref{eq:SdS-beta}, this becomes
\beq
\log\Omega_{S^3}^{\rm eff}
=S_{\dS}-3\log S_{\dS}
 +\log(256\pi^5)+O(S_{\dS}^{-1}).
\label{eq:sphere-weight-entropy-expansion}
\eeq
The leading term is the Gibbons-Hawking value $S_{\dS}=\pi\ell_{\dS}/(2G_N)$ \cite{GibbonsHawking}, and the logarithmic term agrees with the one-loop sphere calculation in pure three-dimensional Einstein gravity \cite{AnninosDenefLawSun,CEM}.  The constant is $5\log(2\pi)+\log8$, with the extra $\log8$ reflecting the normalization mentioned above. The comparison with Einstein gravity thus tests the leading and logarithmic terms in the reference bulk framing. A shift by $m$ units of bulk framing multiplies the sphere weight by $e^{-mS_{\dS}/2}$, changing the leading term in $\log\Omega_{S^3}^{\rm eff}$ to $(1-m/2)S_{\dS}$.

For a conical defect we keep the same effective vacuum functional and change the character of the tube. Consider a nondegenerate macroscopic label with $P_x=i\alpha Q/2$, so that $h_x=(1-\alpha^2)Q^2/4$, with $0<\alpha<1$ held fixed in the semiclassical limit. Here $2\pi\alpha$ is the opening angle of the corresponding nonspinning conical geometry. The modular row is $S_x(P)=2\sqrt2\cos(4\pi P_xP)$, and the vacuum dual remains the one in \eqref{eq:observer-vacuum-residue}. Equation~\eqref{eq:observer-residue-response} gives
\beq
\begin{aligned}
\Omega_x^{\rm eff}
&=\left|\frac{S_x(P_0)}{2P_0}-\frac{S_x(P_1)}{2P_1}\right|^2
\sim 8\beta\sin^2(\pi\alpha)\,e^{2\pi\alpha/\beta},\\
\log\Omega_x^{\rm eff}
&=\alpha S_{\dS}-\log S_{\dS}+O(1).
\end{aligned}
\label{eq:defect-residue-thermodynamics}
\eeq
The leading term is the horizon entropy of the conical de Sitter geometry \cite{HikidaNishiokaTakayanagiTaki}. The change of logarithmic coefficient from $-3$ to $-1$ is consistent with gravitational zero-mode scaling as $-\frac12\dim\operatorname{Isom}$, since the connected isometry group is reduced from $SO(4)$ to $U(1)\times U(1)$ \cite{AnninosDenefLawSun,MaldacenaObservers}. The expansion is at fixed $0<\alpha<1$. Note that we use the Seifert zero framing of the loop. By \eqref{eq:continued-framing-twist}, one additional twist shifts the one-copy $\log\Omega_x^{\rm eff}$ by $2\pi\kappa_x=-(1-\alpha^2)S_{\dS}/2$. Note that simply setting $\alpha=1$ in the defect result does not reproduce the empty geometry result, because of the null-subtraction in \eqref{eq:positive-vacuum-residue-effect}.

We note that the same effective vacuum closing gives both results. In the semiclassical limit the change in the replica contribution when we insert the defect is
\[
S_{n,\rm cap}[x]-S_{n,\rm cap}[\mathbf1]
=(\alpha-1)S_{\dS}+2\log S_{\dS}+O(1),\qquad 0<\alpha<1\ \text{fixed}.
\]
The defect therefore lowers the cap contribution to the entropy across the circle $C$. The sign agrees with the philosophy, that specifying the opening angle restricts the ensemble compatible with empty de Sitter space. The common normalization of the cap drops out of the comparison. For contrast, in unitary compact Chern-Simons theory, $\dim_q x\geq1$, so the line-dependent entropy $\log\dim_q x$ is nonnegative. Here a conical defect instead reduces the effective multiplicity relative to empty de Sitter space. There is no contradiction, because the ratio $\Omega_x^{\rm eff}/\Omega_{\mathbf1}^{\rm eff}$ need not be a {\em microscopic} quantum dimension.

Even though we will suppress the details: the same effective vacuum closing extends to rotating Kerr-dS$_3$ geometries, in the same reference bulk framing and Seifert zero framing of the loop, through the semiclassical label assignment (we follow the Kerr-dS$_3$ notations of \cite{AbbottLowe}):
\[
\zeta=\frac{r_c}{\ell_{\dS}}+i\,\frac{4G_NJ}{r_c},\qquad
P_x=\frac{i\zeta Q}{2},\qquad
h_x=\frac{1-\zeta^2}{4}Q^2,\qquad
\bar h_x=h_x^*,
\]
where $r_c>0$ is the cosmological-horizon radius and $J$ the angular momentum, so the label remains on the CRT fixed locus.
For fixed generic $\zeta$ with positive real part, the logarithm of the effective weight reproduces the leading rotating cosmological-horizon entropy and gives the same logarithmic coefficient as in \eqref{eq:defect-residue-thermodynamics}. There are many directions one can explore from here, but we will leave it for future work.

In the von Neumann algebra discussions of \cite{WittenObservers,CLPW}, including an observer, imposing the gravitational constraint and bounding the observer energy from below lead to a type II$_1$ observer algebra with a finite trace. The choice of trace normalization shifts the entropy by an additive constant. In the replica calculation of Section~\ref{sec:vacuum-cap-approximation}, a common rescaling of the one-copy amplitudes $\Omega_x^{\rm eff}$ adds the same constant to every disk entropy $\log\Omega_x^{\rm eff}$. A natural goal (which we will not undertake here) is to try and interpret the semi-classical limit of the microscopic theory's disk entropy as the entropy of a state on the de Sitter observer algebra. To do this, one would have to show that the observables on $A$ realize the de Sitter observer algebra in the semiclassical limit, and that replica sewing reproduces the entropy of the disk state computed with the finite trace on that algebra. Our replica pattern and the entropy decrease produced by defects provide consistency checks of this observer-algebra interpretation. An explicit identification of the disk observables and states with those of the de Sitter observer algebra would make this comparison more direct. Our effective cap prescription supplies the absolute entropy normalization for such a comparison.

\subsection{An Interpretation for the Hartle-Hawking Wavefunction}
\label{sec:hartle-hawking}

The sphere cut in our theory, has a direct gravitational connection. In three-dimensional Einstein gravity the no-boundary path integral on a ball prepares the Hartle-Hawking wavefunction of the metric on its boundary $S^2$ \cite{HartleHawking}. For empty de Sitter space the round hemisphere has Euclidean action $-S_{\dS}/2$. Sewing it to its conjugate gives $e^{S_{\dS}}$ at leading order, the same leading weight as our effective torus closing.

The same observation extends to conical defects. In the metric description, a massive particle worldline can run through the ball with its two endpoints on the boundary sphere. Its backreaction produces a conical point at each endpoint. The path integral on this ball prepares the Hartle-Hawking state on the time-symmetric $S^2$. Its continuation to future infinity was studied in \cite{ChenHikidaTakiUetoko}, where the wavefunction was identified with a Liouville two-point function of heavy operators. We can instead glue the ball to its conjugate along the time-symmetric sphere, joining the two arcs into a closed observer loop. For opening angle $2\pi\alpha$, the horizon entropy is $S_{\hor}(x)=\alpha S_{\dS}$, and the on-shell Euclidean cap action, including the defect source, is $-S_{\hor}(x)/2$. Evaluating the preparation on the time-symmetric boundary geometry and suppressing fluctuation prefactors, we have
\beq
\Psi_{{\rm HH},x}\sim e^{S_{\hor}(x)/2},
\qquad
Z_{\rm HH}^{\rm sewn}[x]\sim e^{S_{\hor}(x)}.
\label{eq:hh-observer-saddle}
\eeq
Here $Z_{\rm HH}^{\rm sewn}[x]$ is the one-copy response obtained by sewing the two gravitational preparations along their whole boundary. Thus the ball with a defect gives a semiclassical realization of the effective arc introduced at the beginning of this section. Sewing the two balls recovers the leading exponential in \eqref{eq:defect-residue-thermodynamics}, just as sewing two empty hemispheres recovers the leading exponential in \eqref{eq:sphere-weight-entropy-expansion} \cite{HikidaNishiokaTakayanagiTaki}. This comparison uses the amplitude of the closed geometry. 

A natural proposal is that the Hartle-Hawking wavefunction itself describes, at macroscopic resolution, an ensemble of microscopic sphere states compatible with the geometry $[x]$. In this interpretation, expectation values of macroscopic observables in the Hartle-Hawking preparation are reproduced by an average over the ensemble. Its multiplicity would then account, at leading exponential order, for the factor $e^{S_{\hor}(x)}$ obtained by sewing the ball to its conjugate, as proposed in Section~\ref{sec:vacuum-cap-approximation}. The replica argument there explains how the same factor enters the disk entropy. In the smooth-horizon approximation, cyclically joining the $n$ replicas gives a single $S^3$ with the original tube insertion and leading amplitude $e^{S_{\hor}(x)}$. Closing each replica separately gives $n$ copies of this geometry with combined amplitude $e^{nS_{\hor}(x)}$. The ratio is therefore $e^{(1-n)S_{\hor}(x)}$ at leading order, giving a disk R\'enyi entropy of $S_{\hor}(x)$. 

Finally, the ``pair creation" picture suggests a natural entanglement interpretation of the Hartle-Hawking preparation across the two disks of the spherical cut, with the associated horizon entropy captured by our effective replica construction. A related Euclidean preparation of entangled observer pairs was discussed in \cite{CLPW}.

\paragraph{Vilenkin and Post-Selection.} It is also useful to compare this picture with Vilenkin's tunneling prescription \cite{VilenkinQuantumCosmology}. In the simplest closed de Sitter minisuperspace model, the Hartle-Hawking state contains expanding and contracting WKB branches, while the tunneling state is purely outgoing. Suppressing prefactors and constant phase shifts, their conventional large-volume forms are
\beq
\Psi_{\rm HH}\sim e^{S_{\dS}/2}
\left(e^{iW_{\rm out}}+e^{-iW_{\rm out}}\right),
\qquad
\Psi_{\rm V}\sim e^{-S_{\dS}/2}e^{iW_{\rm out}}.
\label{eq:hh-vilenkin-branches}
\eeq
Here $W_{\rm out}$ is the Lorentzian Hamilton-Jacobi phase of the expanding branch. At fixed $\ell_{\mathrm{dS}}/G_N$, the expanding component of the Hartle-Hawking wavefunction differs from the tunneling wavefunction by the constant factor $e^{S_{\dS}}$. They therefore define the same outgoing WKB ray in this sector. This suggests viewing the normalized Vilenkin state at large volume as the Hartle-Hawking state conditioned on expansion, in a semiclassical regime where the two branches admit a physical probability interpretation\footnote{Similar ideas can be found in de Alwis \cite{deAlwis}. He discusses decoherence between the expanding and contracting branches, and notes that ``the only difference between the two probabilities is in the prefactor".}. 

This interpretation can be viewed as a statement about the normalized conditional state, while the unnormalized sphere cut retains the ``ensemble of states" interpretation above. Post-selection therefore has a natural place within the observer theory's framework of conditional probabilities ~\eqref{eq:relational-probabilities}. Note also that this interpretation is more robust when the cosmological constant is a UV parameter of the theory (which is the case in our observer theory), and not the minimum of an effective scalar potential. When the field is dynamical, the normalization argument seems less plausible.  

A full microscopic realization of these comments would require identifying how observer measurements distinguish expansion from contraction and constructing the corresponding physical selection map. Some recent work on gravity path integrals in the context of Hartle-Hawking and Vilenkin states is collected in \cite{FeldbruggeLehnersTurok,DiazDorronsoroEtAl,VilenkinYamada,DiTucciLehners,NarainBoundaryConditions,AiligaMallikNarain,LehnersReview}.

\section{Conformal Relational Theory: The dS/CRT Correspondence}
\label{sec:discussion}

We have explored how bulk bootstrap, together with a suitable notion of positivity, can provide a framework for microscopic quantum theories associated to de Sitter space. While we have not been able to pin down all the details, the {\em existence} of a concrete path forward seems clear: one should look for theories that are crossing-consistent and lead to the same $S^3$-amplitudes under sphere and torus cuts. The latter leads to a privileged notion of a torus closing. We should use the CRT network reversal that we described, to impose positivity.

We have called these 2+1 dimensional quantum theories, Conformal Relational Theories (CRT). The motivation behind the nomenclature is threefold. (1) These theories are defined using the analytically continued {\em conformal} (here, Virasoro) gluing calculus. (2) The structure that emerges has a natural place for observers and {\em relational} quantum mechanics. (3) Finally, CRT conjugations played an essential role in making the construction possible, and also in defining positivity -- so a pun on CRT seems appropriate. 

The crucial question of course, is whether non-trivial\footnote{It is easy to check that the trivial theory with only an identity label passes various bootstrap, closure and positivity conditions. Note however that the state counting interpretation of (\emph{effective}) closure only meaningfully kicks in when the theory is holographic.}  theories of this kind, exist! In fact, analytically continued bootstrap and positivity were discussed previously for de Sitter quantum gravity, in Section 6 of \cite{CK}. At the time, it was already clear that the skeleton and the kernel integrals are meaningful and have the necessary positivity structure, including the results we have reported here in detail in Section \ref{sec:results}. However, the existence question of individual bootstrapped CRTs was murky. What has changed now is that we have explicit evidence (including closing and positivity, not just 4-point sphere bootstrap) for non-trivial, interacting, generalized minimal model CRTs \cite{GMM}. This includes evidence for a microscopic closing: a bootstrap-constrained, well-defined linear functional on torus preparations, that is {\em not} a normalizable state in the torus Hilbert space \cite{GMM}. Loosely, such generalized minimal model CRTs are to de Sitter quantum gravity, what minimal models are to holographic CFTs. We emphasize however that we have {\em not} been able to find direct evidence for explicit {\em holographic} CRTs: perhaps this is unsurprising because {\em pure} Virasoro holographic CFTs  are also hard to come by. 

Despite their close connection to CFTs, CRTs do not seem to have a local $d=2$ description. Their positivity is naturally formulated on spatial slices in 2+1 dimensions. Yet, it is interesting to note that they are naturally ``holographic" in the sense that they do not have true bulk local degrees of freedom.  The way holography is realized here is {\em not} in terms of an asymptotic screen, as in AdS/CFT. The reduction in degrees of freedom happens because the theory is fundamentally not a local field theory in the bulk. It is a Wilson network theory built using a topological skeleton. We encountered the Gibbons-Hawking entropy as a plausible statement about the spectrum of compatible microscopic states at macroscopic resolution, and it had parallels to the Cardy growth in holographic CFTs.

Even though we will not elaborate on it here, the gluing philosophy we have discussed in this paper (as well as the CRT operation) naturally generalizes to higher dimensions, with the Virasoro skeleton replaced by the analytically continued conformal BF  TQFT skeleton \cite{CK}. This is a natural path to building de Sitter quantum gravity in higher dimensions. 

Our approach puts the philosophy of Banks and Fischler \cite{BanksFischler} (see also the thought-provoking paper by Papadodimas \cite{Papadodimas}) on the smallness of the cosmological constant, on a concrete footing. In effect, they view the cosmological constant as a parameter of the UV complete theory. This is manifestly true for us: in $d=2$, the cosmological constant is controlled by a freely tunable parameter ($c$ or $\lambda$),  and in $d>2$ we expect it to be a parameter to be bootstrapped (loosely, $C_T$ in \cite{CK} after analytic continuation). The naturalness of its smallness then becomes the question of whether one can identify a dynamical mechanism that allows bootstrapped solutions to exist with a large value for this parameter. In supersymmetric AdS theories, supersymmetry provides such a mechanism. An interesting possibility is that superconformal skeletons \cite{Pradipta} associated to $d=3$ super-BF theory, after analytic continuation, may provide a similar understanding for the smallness of the cosmological constant in the real world.

\section{Acknowledgments}\label{Ack:Comment}

Both \cite{CK} and the present paper are ``analytic continuations'' of ideas first appreciated in \cite{Pathak} with Pradipta Pathak. I am grateful to Romesh Kaul for warm words of encouragement on the proposal in \cite{CK}, and Vishal Gayari for two excellent lectures on the RCFT sewing calculus. I thank ChatGPT for discussions and (especially) explanations on TQFT-related matters, and Claude for critical reviews of the draft. The calculations in this paper are elementary, but because of the various conjugations and signs, I have double-checked them with AI. I take responsibility for any errors.

\appendix

\section{Effective Vacuum Cap from the Three-Point Block}
\label{app:three-point-cap}

In a two-dimensional CFT, the sphere two-point function of a primary at the origin and a conjugate primary at infinity gives the inner product of the corresponding states in radial quantization. Since $\langle j|i\rangle=\langle j|\mathbf1|i\rangle$, we can read off this inner product from the sphere three-point function with the identity inserted at $z=1$. What makes this observation special for  $c \in \IR$ for Virasoro gluing is the {\em existence} of a CFT whose three-point coefficient is precisely the inverse metric on Virasoro three-point blocks: Liouville CFT realizes this identification in the normalization of \cite{CEZ1}. Taking the middle insertion to the identity in its three-point coefficient $C_0$, therefore lets us recover its primary pairing directly from the block sewing data.

After the dS continuation, we do not have the luxury of Liouville, but the analogous identity insertion operation still makes sense. So the question emerges: what is its interpretation? On the real Liouville contour, inserting the identity evaluates a wave packet at the momentum of the remaining leg (as we will see). We will carry this idea over to de Sitter, where the analogue of the wave-packet coefficient comes from the modular expansion of a macroscopic observer tube's character. For holographic CRTs, we expect these paired modular coefficients to describe the macroscopic spectral profile (in the dual channel) that distinct microscopic preparations approximate. This motivates the effective vacuum cap of Section~\ref{sec:observer-residue-closure}. We elaborate these points below. 

Let us first review the 2D CFT claim. Take $0<b<1$ and $Q=b+b^{-1}$. A primary of momentum $P>0$ at the origin prepares a ket $|P\rangle$, and one of momentum $y>0$ at infinity prepares a bra $\langle y|$. Inserting the third primary at $z=1$ gives the matrix element
\[
\langle y|V_{p_\epsilon}(1)|P\rangle=C_0(p_\epsilon,y,P).
\]
We work in the Liouville parametrization of the primary and have chosen $p_\epsilon=i(Q/2-\epsilon)$, so that $h(p_\epsilon)=\epsilon(Q-\epsilon)$. As $\epsilon\downarrow0$ this insertion approaches the Liouville identity, and the matrix element must reduce to $\langle y|P\rangle$. Since the momenta label a continuum of states, the limit is distributional. For small $\epsilon$ the matrix element develops a narrow peak centered at $P=y$, with leading singular part
\beq
C_0(p_\epsilon,y,P)\ \sim\ \frac{1}{\rho_0(y)}
             \frac{\epsilon}{\pi\big[(P-y)^2+\epsilon^2\big]},
\label{eq:app-identity-kernel}
\eeq
where $\rho_0$ is the modular vacuum row in \eqref{eq:rho0}. At $P=y$ the height of the peak gives the diagonal pole $1/[\pi\epsilon\,\rho_0(y)]$ in eq.~(2.45) of \cite{PostTsiares}. Its width is of order $\epsilon$, so its area in $dP$ tends to $1/\rho_0(y)$. The identity limit thus reproduces the primary inner product $\langle y|P\rangle=\delta(P-y)/\rho_0(y)$ of Liouville in the normalization of \cite{CEZ1}. The Virasoro Ward identities then determine the pairing of descendants. 

To clarify the intuition that we will use, take a smooth function $g$ of compact support in $P>0$. The measure for sewing primaries is $\rho_0(P)\,dP$, so the corresponding wave packet is
\[
|g\rangle=\int_0^\infty \rho_0(P)\,g(P)\,|P\rangle\,dP.
\]
Sewing this packet to the three-point function and taking the identity limit gives
\beq
\begin{aligned}
\mathscr R_y[g]
&\equiv \lim_{\epsilon\downarrow0}\langle y|V_{p_\epsilon}(1)|g\rangle\\
&=\lim_{\epsilon\downarrow0}\int_0^\infty
  \rho_0(P)\,C_0(p_\epsilon,y,P)\,g(P)\,dP
=g(y).
\end{aligned}
\label{eq:app-packet-evaluation}
\eeq
The delta function sets $P=y$, and the sewing measure cancels the factor $1/\rho_0(y)$. Removing the insertion at $z=1$ thus reads off one coefficient of the packet. The momentum $y$ on the remaining leg is still free.

This wave packet picture suggests a perspective on how one should interpret things after analytic continuation. In order to do a vacuum closing, we use the modular $S$-row of the macroscopic observer tube to specify the wave packet coefficient in the complementary channel. The paired modular kernel specifies this macroscopic coefficient profile. As discussed in Section~\ref{sec:vacuum-cap-approximation}, we expect the effective vacuum closing to capture the (approximate) multiplicity of independent microscopic sphere states compatible with the same macroscopic observer data.\footnote{There is a loose parallel here with the high-lying spectrum of a holographic 2D CFT, where the averaged density of primaries can be approximated using the modular vacuum $S$-row in each chiral sector.} For the {\em effective} vacuum cap closing (as a type of torus channel smooth horizon approximation), below we will use intuition from the null-subtracted vacuum character to decide which coefficients to read off and how to combine them.

In the rational example of Section~\ref{sec:observer-torus-cap}, gluing in the empty solid torus selects the vacuum coefficient of the $S$-transformed tube. For a Virasoro tube carrying $x$, the transform of its character gives a chiral coefficient density $S_x(P)\,dP$ in the complementary channel. Already at real $b$, the vacuum lies outside the normalizable continuum \cite{CEZ1}, so there is no vacuum term to select directly from this expansion. Our effective closing instead uses the analytically continued coefficient density. One nuance is that the effective cap of Section~\ref{sec:observer-residue-closure} uses the coefficient per unit conformal weight $h$, as opposed to the density in $P$. This is natural since the observers are naturally labeled by $h_x$ as we have discussed. (This was also suggested in the calculation of \cite{CEM}.)

With these understandings, we can connect the present discussion to Section~\ref{sec:observer-residue-closure}. The Liouville primary pairing in \eqref{eq:app-packet-evaluation} reads off the value $g(y)$ of the packet coefficient. To use it for the torus, we must specify which function we want it to read off. For a tube carrying $x$, the modular transform of $\chi_x$ gives the density $\omega=S_x(P)\,dP$ in the complementary channel. Via the conformal weight $h$, as discussed in Section~\ref{sec:observer-residue-closure}, a general density can be written as $\omega=f(P)\,dP=\widetilde f(h(P))\,dh = f(P)/(2P)\, dh$.

Before the dS continuation, one can take $0<b<1$ and fix the bra momentum $y>0$ on the real Liouville contour. We can choose a smooth packet whose coefficient $g(P)$ agrees with $f(P)/(2P)$ near $P=y$. Its shape elsewhere drops out because the identity limit localizes this pairing at $P=y$. Thus
\beq
\lim_{\epsilon\downarrow0}\langle y|V_{p_\epsilon}(1)|g\rangle
=g(y)=\widetilde f(h(y))
=\frac{f(y)}{2y}
\equiv \mathcal C_{h(y)}[\omega].
\label{eq:app-cap-evaluation}
\eeq
This reproduces the evaluation functional used in Section~\ref{sec:observer-residue-closure}, initially on the real Liouville contour. For analytic $f$, we can continue the resulting function $f(y)/(2y)$ in $b$ and $y$. This lets us evaluate the density at a weight $h_\star$ even when the corresponding momentum $P_\star$ lies off the original contour. At the chosen nonzero root of $h(P)=h_\star$, we have $h(P)-h_\star=(P-P_\star)(P+P_\star)$. The residue of $\omega/(h(P)-h_\star)$ at $P_\star$ is therefore $f(P_\star)/(2P_\star)$. This is the evaluation $\mathcal C_{h_\star}[\omega]$ written in residue form in \eqref{eq:observer-weight-residue}.

Continuing the evaluation to $y=P_0$ gives $\mathcal C_{h=0}$. For the empty complementary torus, the level-one null subtraction in the vacuum character motivates the difference $\mathcal C_{\mathbf1}=\mathcal C_{h=0}-\mathcal C_{h=1}$, with both evaluations on the branch chosen in \eqref{eq:observer-vacuum-residue}. For the tube carrying $x$, the chiral response is then $a_x^{\rm res}=\mathcal C_{\mathbf1}[S_x(P)\,dP]$, as in \eqref{eq:observer-residue-response}. CRT pairs this number with its complex conjugate.  The resulting $\Omega_x^{\rm eff}=|a_x^{\rm res}|^2$ is the one-copy (in the sense of replica copies) weight of the closed geometry. On the $S^2$ cut, the replica sewing ``smooth horizon" hypothesis of Section~\ref{sec:vacuum-cap-approximation} gives $\log\Omega_x^{\rm eff}$ as the cap result for the disk entropy. As discussed in the main text, the same replica pattern motivates interpreting $\Omega_x^{\rm eff}$ as the effective multiplicity of microscopic $S^2$-channel states compatible with the macroscopic geometry $[x]$, whenever the smooth-horizon description applies.

\end{document}